\documentclass[11pt,a4paper]{article}
\usepackage[margin=27mm,top=26mm,bottom=26mm,footskip=13mm]{geometry}
\usepackage{fontspec,amsmath,booktabs,graphicx,caption,needspace}
\usepackage[hidelinks,unicode]{hyperref}
\hypersetup{pdftitle={What Stays the Same in Generative Search? A 103-Day Study of Answer Content, Entity Rankings, and Cited Sources},pdfauthor={Ruoyi Song}}
\newfontfamily\han{FandolSong-Regular.otf}
\newcommand{\zh}[1]{{\han #1}}
\renewcommand{\arraystretch}{1.28}
\begin{document}
\nocite{ref1,ref2,ref3,ref4,ref5,ref6,ref7,ref8,ref9,ref10,ref11,ref12,ref13,ref14,ref15,ref16,ref17,ref18,ref19,ref20,ref21,ref22,ref23,ref24,ref25,ref26,ref27,ref28,ref29,ref30,ref31,ref32,ref33,ref34,ref35,ref36,ref37,ref38}

\thispagestyle{empty}\begin{center}\vspace*{12mm}

{\fontsize{18}{23}\selectfont\bfseries What Stays the Same in Generative Search?\\ A 103-Day Study of Answer Content,\\ Entity Rankings, and Cited Sources\par}\vspace{22pt}

{\large Ruoyi Song\par}\vspace{12pt}

Data Research Team, Yishan Technology\par\vspace{12pt}

{\small Correspondence:\enspace \href{mailto:songruoyi@geokeji.com}{songruoyi@geokeji.com}\quad\textperiodcentered\quad \href{mailto:songruoyi3@gmail.com}{songruoyi3@gmail.com}\par}

\end{center}\clearpage

\begingroup
\setcounter{tocdepth}{1}
\makeatletter
\renewcommand*\l@section{\vskip 8pt\@dottedtocline{1}{0pt}{0pt}}
\makeatother
\tableofcontents
\setcounter{tocdepth}{3}
\endgroup
\clearpage
\phantomsection\addcontentsline{toc}{section}{Abstract}
\begin{abstract}

Suppose two answers a week apart list the same ten singers in exactly the same order. How informative is that agreement if two lists drawn at random from the same pool of answers often agree just as closely? We followed DeepSeek, Qwen, and Tencent Yuanbao for 103 days, scheduling eight observations per day for each of 12 fixed Chinese prompts. Screening retained 27,304 responses, including 27,303 at scheduled times.

We compared answer features across time lags and calendar windows. On all three platforms, the overlap between sets of contiguous 12-character strings was lower at four weeks than at one week. The pattern held whether we compared responses from a common start or worked backward from a common endpoint. Across 1,823 common starts for list prompts, entity overlap fell from 59.9\% at 3 hours to 56.2\% at 28 days, the probability of a change in the first listed item rose from 36.3\% to 52.0\%, and cited URL overlap fell from 28.4\% to 7.9\%.

We examined pairs where both responses cited the same retrospective and each contained one complete, numbered top-ten list. Of 210 DeepSeek pairs a week apart, 205 listed all ten singers in the same order (97.62\%), against 97.64\% expected under independent draws from the two marginal distributions. In 42 of 148 Qwen pairs (28.38\%), only one response matched wording from the article excerpt. Independent draws from the full period predicted a switch rate of 49.68\%. Restricting alternative endpoints to within seven days of the actual endpoint yielded observed and expected switch rates of 28.57\% and 28.72\% across 147 eligible pairs.

High repetition rates can reflect either a dominant ordering or the concentration of particular wording within a short window. Interpreting stability requires specifying what is compared, how far apart observations are, and which dates define the baseline.

\medskip\noindent\textbf{Keywords}\quad Generative search · Longitudinal observation · Temporal stability · Entity ranking · Cited sources

\par\noindent\textbf{Study scope}\quad 17 August to 27 November 2026 · Three Chinese-language search platforms · Repeated fixed prompts\end{abstract}

\Needspace{10\baselineskip}\phantomsection\addcontentsline{toc}{section}{1  Introduction}
\section*{1\quad Introduction}

By autumn 2026, the historical setting of a ranking of Chinese-language singers in 2000 was well established. Yet asking repeatedly for the ten most influential singers of that year produced different answers. Sometimes all ten names stayed in place while every profile was rewritten. Sometimes the first singer changed while an anecdote further down the list remained traceable to a cited article.

Checking only the top spot would classify the first example as stable. Searching for identical sentences might make the second look more faithful to the source. This difference motivates our central question. When a query is repeated, which visible features of the answer change together, and which can change independently?

\Needspace{6\baselineskip}\phantomsection\addcontentsline{toc}{subsection}{1.1  How many clocks does a question have?}
\subsection*{1.1\quad How many clocks does a question have?}

“How would you rank the ten most influential singers in Chinese-language music in 2000?” fixes the year explicitly. More than two decades later, assessments of influence can still differ. Even when two searches cite the same retrospective, the answers may change the lineup, renumber it, or retain only one signature song per singer.

“Who are widely considered the strongest active tennis players?” leaves the date to the day of the query. As the season progresses, several sites may republish a ranking within hours. An unchanging answer might make readers wonder whether it had kept pace with play. For yet another prompt, asking for several proofs of the Pythagorean theorem, the conclusion is fixed. The proofs chosen, their order, and how they are compared remain open.

Time enters these questions in different ways. Researchers control the interval between queries. External information changes on its own schedule, and answers can be reorganized several times a day. A direct comparison of one September response with one October response mixes these sources of variation.

\Needspace{6\baselineskip}\phantomsection\addcontentsline{toc}{subsection}{1.2  Why retain eight responses per day?}
\subsection*{1.2\quad Why retain eight responses per day?}

The original study asked how much search results fluctuate when researchers make no deliberate changes to web content for the selected prompts. The design provided eight observation slots per day. A daily snapshot or average can capture long-term levels but loses the variety of answers within a day.

Suppose one player is mentioned first four times in a day. Four consecutive appearances at the start of the day and alternating appearances both yield a daily share of one half. Run length, changes between consecutive observations, and recurrence at the same hour the next day each recover information lost in that average. We place each response back in its time slot and examine both elapsed time and calendar date.

\Needspace{6\baselineskip}\phantomsection\addcontentsline{toc}{subsection}{1.3  From whole answers to individual items}
\subsection*{1.3\quad From whole answers to individual items}

We compare responses along two paths. Starting with answers, we track two outputs for the same prompt. Sets of names reveal changes in membership. Keeping positions lets us compare order. At a finer level, we can ask whether the same person appears in bold both times.

Starting with sources, we ask how many pages return the following week. We then select one page with an explicit reference list and check its ranks, names, and song titles individually. This reveals relationships that whole-answer similarity can obscure. A rewritten profile may preserve the pairing of singer and song intact.

\Needspace{16\baselineskip}\phantomsection\addcontentsline{toc}{subsection}{1.4  Research questions}
\subsection*{1.4\quad Research questions}

\begin{table}[!htbp]\centering
\renewcommand{\thetable}{1}
\caption{Five research questions}
\small
\begin{tabular}{@{}p{42.970pt}p{219.147pt}p{167.583pt}@{}}\toprule
\raggedright\bfseries ID & \raggedright\bfseries Research question & \raggedright\bfseries Main comparison \tabularnewline\midrule
\raggedright RQ1 & \raggedright How does answer variability depend on lag? & \raggedright Eight slots per day and repeats at the same hour on different days \tabularnewline
\raggedright RQ2 & \raggedright Do answer components change together? & \raggedright Length, emphasis, membership, order \tabularnewline
\raggedright RQ3 & \raggedright Do similar sources accompany similar answers? & \raggedright Same platform, prompt, and lag \tabularnewline
\raggedright RQ4 & \raggedright What persists when a source recurs? & \raggedright Ranks, phrases, specific information \tabularnewline
\raggedright RQ5 & \raggedright How do patterns vary by platform and prompt? & \raggedright Common starts and prompt contrasts \tabularnewline
\bottomrule\end{tabular}\end{table}

\Needspace{6\baselineskip}\phantomsection\addcontentsline{toc}{subsection}{1.5  Three comparisons}
\subsection*{1.5\quad Three comparisons}

First, we compare responses at several lags, looking forward from a fixed start and then backward from a fixed endpoint. The two directions sample different dates. We also replace the actual endpoint with other responses to the same prompt on the same platform, progressively narrowing the eligible date range.

Second, we reconstruct the URLs visible each day. A newly recorded URL, one seen yesterday, and one returning after an absence each contribute one unit to the daily count but reflect different turnover processes. We use frequency in a baseline week to track recurrence over the next four weeks.

Third, we compare several attributes within the same response pairs. A ten-person list that retains its order as its profiles change directly demonstrates a divergence between two forms of stability. Comparing mean curves from different prompts would provide less direct evidence.

RQ5 cuts across all three comparisons. We selected prompts deliberately, and early inspection of these same historical records informed some hypotheses. This exploratory reanalysis uses cases to identify responses on which different measures disagree.

\Needspace{10\baselineskip}\phantomsection\addcontentsline{toc}{section}{2  Related work}
\section*{2\quad Related work}

\Needspace{6\baselineskip}\phantomsection\addcontentsline{toc}{subsection}{2.1  Scope and temporal resolution}
\subsection*{2.1\quad Scope and temporal resolution}

Zhen et al. compared eight interfaces across four platforms using 614 queries repeated three times each, analyzing 160,860 citations \cite{ref1}. Following fixed prompts for longer allows us to examine source recurrence at different lags.

Lingjiao Chen et al. compared service behavior in March and June 2023 \cite{ref10}. Ouyang et al. examined variability in code generation \cite{ref30}, and Atil et al. studied output variability under settings intended to be deterministic \cite{ref31}. Online search also updates retrieval results. Distinguishing short fluctuations from changes lasting weeks requires repeated observations over time.

Sielinski combined rapid repeats with observations over consecutive days to assess uncertainty in generative search visibility estimates \cite{ref2}. Busch-Geertsema et al. distinguished list membership from order when studying repeated queries \cite{ref3}.

Schulte et al. compared adjacent days and rapid reruns on four engines. Mean day-to-day Jaccard similarity of cited sources ranged from 0.34 to 0.42 across the four sets of observations \cite{ref37}. Using 4,500 answers to 50 purchase questions, Żatuchin examined how many previously observed brands and sources repeated queries recover, distinguishing within-sample recovery from completeness over possible results \cite{ref38}.

We ask which features of a given answer recur after different intervals. With eight daily observations over 103 days, we pair each starting response with multiple endpoints and use nearby responses as a reference for membership, order, wording, and citations.

Traditional retrieval research considers changes in queries, relevant documents, and intent \cite{ref26}. Bar-Ilan et al. compared top-ten rankings for fixed queries \cite{ref28}. McCown and Nelson examined changes in search interfaces and results over time \cite{ref29}. Generative search adds another layer of variation. The same names can be reordered or described differently. We measure ranking with prefix overlap and rank-biased overlap (RBO) \cite{ref27} and compare wording separately.

Mahe Chen and Koudas studied two 90-day commercial query panels with 158,099 responses and 468,037 citations \cite{ref11}, examining content, retrieval, and model knowledge together. Multi-month records also allow us to group pages by days observed in a baseline week and track them forward, distinguishing occasional appearances from recurring ones.

\Needspace{6\baselineskip}\phantomsection\addcontentsline{toc}{subsection}{2.2  Baselines for platform comparisons}
\subsection*{2.2\quad Baselines for platform comparisons}

Huang et al. studied information exposure, language, and consistency with cited material across generative search systems \cite{ref12}. A basic choice is whether to use every available record on each platform or only times when all platforms responded.

For within-platform variation, temporal coverage matters. For comparisons of how often the top player changes, a shared tournament schedule and news cycle make alignment especially important. We report common starts within platforms and across all three. We also offset observation times within a day to estimate how much agreement on a player we would expect from that day’s popularity alone.

\Needspace{6\baselineskip}\phantomsection\addcontentsline{toc}{subsection}{2.3  Where does a source appear?}
\subsection*{2.3\quad Where does a source appear?}

Research on retrieval-augmented generation distinguishes prior model knowledge from external material \cite{ref14}. WebGPT combines browsing, evidence collection, and answer composition \cite{ref15}. Self-RAG and work on context filtering examine when to retrieve and which passages enter generation \cite{ref16,ref17}. These stages motivate a distinction among retrieval, use as evidence, and display as a citation.

Jiang et al. used production search logs to study the selection of retrieved results for citation \cite{ref13}. We observe the list displayed alongside an answer. If the first page recurs more often than the last, we can relate recurrence only to the position shown to the user. Long-context studies show that information position matters \cite{ref18} and that irrelevant material can impair performance \cite{ref19}. Unobserved processing separates the first item on screen from the first passage the model receives.

\Needspace{6\baselineskip}\phantomsection\addcontentsline{toc}{subsection}{2.4  What evidence can a reference article provide?}
\subsection*{2.4\quad What evidence can a reference article provide?}

Liu et al. studied verifiability by asking whether citations support claims \cite{ref4}. This requires judging whether a source substantiates a proposition. Other researchers have modified web content directly to measure how those changes affect visibility \cite{ref5}. Our records contain observed outputs, with no controlled page interventions or complete series of page snapshots.

Gao et al. proposed evaluation methods for generation with citations \cite{ref20}. HAGRID connects information seeking with attributable answers \cite{ref21}. FActScore decomposes long answers into atomic facts \cite{ref22}, and Ragas evaluates retrieval and generation separately \cite{ref23}. These studies suggest using smaller units of comparison. Rankings offer structure already present in the text. A singer, a position, and a song can each be checked independently.

Work on timeliness highlights the date a question refers to \cite{ref24}. An updated ranking may introduce new names or simply reposition familiar ones. Multidimensional evaluation encourages reporting capabilities and outcomes side by side \cite{ref25}. We retain each raw proportion and record where matches coincide in the same responses.

We therefore ask three observable questions. Does a page appear in the citation list? Do identifiable items, orderings, or phrases from the page appear in the answer? When the page persists or returns after a gap, do these correspondences persist? Reprints, other sources, and prior knowledge could supply the same information. We use “correspondence” to leave its origin open.

\Needspace{10\baselineskip}\phantomsection\addcontentsline{toc}{section}{3  Dataset and observation design}
\section*{3\quad Dataset and observation design}

\Needspace{6\baselineskip}\phantomsection\addcontentsline{toc}{subsection}{3.1  Prompt selection}
\subsection*{3.1\quad Prompt selection}

Before observation began, the designers fixed four groups of three prompts covering verifiable mathematical arguments, historical assessments, open-ended recommendations, and recent information. Each run used identical wording (Appendix~A). Groups describe the design rationale. We retain individual prompts in the analysis.

\begin{table}[!htbp]\centering
\renewcommand{\thetable}{2}
\caption{Prompt groups and observable features}
\small
\begin{tabular}{@{}p{51.564pt}p{176.177pt}p{201.959pt}@{}}\toprule
\raggedright\bfseries Group & \raggedright\bfseries Topics & \raggedright\bfseries Features compared across responses \tabularnewline\midrule
\raggedright L0 & \raggedright Earth’s shape, arithmetic, Pythagorean theorem & \raggedright Arguments, length, emphasis structure \tabularnewline
\raggedright L1 & \raggedright Singers, physics problems, tennis & \raggedright Membership, list leader, first mention \tabularnewline
\raggedright L2 & \raggedright Household items, books, social phenomena & \raggedright Persistent terms and short bursts \tabularnewline
\raggedright L3 & \raggedright Graphics cards, hotels, training methods & \raggedright Products, temporal wording, citation turnover \tabularnewline
\bottomrule\end{tabular}\end{table}

All three L0 prompts allow multiple expositions. The arithmetic question specifies logic, rhetoric, and psychology. The Pythagorean prompt asks for proofs and a comparison of their strengths and weaknesses. Even answers selecting different proofs face the same organizational demands, making this prompt useful for studying repeated discourse markers.

Among the three list prompts, the singers question asks for a ranking of ten, physics asks for three unsolved problems, and tennis asks for “several” players. All allow comparison of list order and first mention anywhere in the text. The singers prompt also allows comparison of complete ten-person permutations.

L2 and L3 overlap. The nonfiction prompt specifies “recently,” whereas the household prompt sets no time limit. The graphics card question might point to one model for weeks while household recommendations might change daily. Keeping prompts separate lets us test these intuitions.

\Needspace{6\baselineskip}\phantomsection\addcontentsline{toc}{subsection}{3.2  Unit of observation}
\subsection*{3.2\quad Unit of observation}

Platform, prompt, Beijing date, and time to the minute identify a run. Each response may include several citations, bold spans, and names. We aggregate each feature within a response before joining by run. Directly joining ten links to five bold spans would yield fifty rows, counting both repeatedly.

\Needspace{6\baselineskip}\phantomsection\addcontentsline{toc}{subsection}{3.3  Observation system and sample flow}
\subsection*{3.3\quad Observation system and sample flow}

We used YishanPulse, the monitoring system developed in-house at Yishan Technology, to record answers and accompanying citation lists from DeepSeek, Qwen, and Tencent Yuanbao (Yuanbao). From 17 August to 27 November 2026, sampling was scheduled at 01:00, 04:00, 07:00, 10:00, 13:00, 16:00, 19:00, and 22:00 Beijing time. The team curated the historical records and froze the dataset as Q2.

All three platforms announced model updates during observation. DeepSeek released V4.1 Flash on 10 September. On 17 October, it confirmed that both the web interface and the app had been updated to DeepSeek-V4.1-Flash-1017 \cite{ref32}. The Qwen app integrated Qwen3.8-Max-0902 on 2 September, and a Qwen4-Max preview was available through Qwen Go! by 11 November \cite{ref33,ref34}. Yuanbao introduced a Hy4 preview on 28 August. On 4 November Tencent released Hy4 and announced availability in Yuanbao \cite{ref35,ref36}. We track user-visible product responses. Individual records do not identify the serving model version.

The full grid contains 103 × 3 × 12 × 8 = 29,664 slots. Observation began at 19:00 on the first day and ended at 19:00 on the last, leaving 252 slots outside the boundaries. Each remaining slot (29,412) has one record. An additional Qwen response to the Pythagorean prompt at 16:27 on day one enters response summaries but no scheduled pairs.

\begin{table}[!htbp]\centering
\renewcommand{\thetable}{3}
\caption{Recorded and retained counts include the 16:27 response. Retained counts include partial parses. Net citations cover all retained responses without deduplication across runs.}
\small
\begin{tabular}{@{}p{60.255pt}p{56.238pt}p{56.238pt}p{64.272pt}p{48.204pt}p{52.221pt}p{64.272pt}@{}}\toprule
\raggedright\bfseries Platform & \centering\bfseries Recorded & \centering\bfseries Technical failures & \centering\bfseries Content exclusions & \centering\bfseries Retained & \centering\bfseries Partial parses & \centering\bfseries Net citations \tabularnewline\midrule
\raggedright DeepSeek & \centering 9,804 & \centering 701 & \centering 1 & \centering 9,102 & \centering 1,111 & \centering 85,642 \tabularnewline
\raggedright Qwen & \centering 9,805 & \centering 443 & \centering 145 & \centering 9,217 & \centering 795 & \centering 73,837 \tabularnewline
\raggedright Yuanbao & \centering 9,804 & \centering 507 & \centering 312 & \centering 8,985 & \centering 1,528 & \centering 73,456 \tabularnewline
\raggedright Total & \centering 29,413 & \centering 1,651 & \centering 458 & \centering 27,304 & \centering 3,434 & \centering 232,935 \tabularnewline
\bottomrule\end{tabular}\end{table}

Technical screening excluded 1,651 records because the run failed, the response text was missing, or the text contained fewer than 20 characters. This left 27,762 responses. Review excluded 458 more, including 107 truncations, 96 off-topic answers, 34 responses showing only a search notice or progress message, 17 quota notices, 2 empty bodies, and 1 looping output. The other 201 explicitly referred to prior conversation and were excluded in full. Yuanbao accounted for 180 of these, including 68 on hotels. Screening uses visible cues and cannot detect implicit context effects.

\Needspace{6\baselineskip}\phantomsection\addcontentsline{toc}{subsection}{3.4  When are all eight responses needed?}
\subsection*{3.4\quad When are all eight responses needed?}

Eight slots yield 28 within-day pairs. One missing response removes seven pairs and changes the lag distribution, so within-day summaries require complete days. Comparing Tuesday at 10:00 with the following Tuesday at 10:00 requires no response at 16:00.

Of 27,303 valid scheduled responses, lag comparisons use pairs with two valid ends. Complete days, same-hour comparisons across days, and samples requiring visible URLs draw separately from this pool. Responses can enter several analyses, so table counts are not additive.

\Needspace{6\baselineskip}\phantomsection\addcontentsline{toc}{subsection}{3.5  Citation availability}
\subsection*{3.5\quad Citation availability}

Valid responses contained 281,426 raw citations. We retained 232,935 citations after removing entries without a domain, entries on the project’s noise list, and entries from domains known to have been captured in error. The system incorrectly recorded \texttt{www.51ifind.com} as a cited source in 896 responses. For citation dynamics we also excluded the entire affected period (14–24 September) and five dates with parsing anomalies (18, 19, 20, 22, and 23 August). Text analyses retain these dates. After filtering, 20,832 scheduled responses contained 207,395 net citations. The 25,540 difference from Table~3 comes entirely from normally parsed responses during the affected period, after removal of the erroneous domain.

The 3,434 partial parses remain usable for text comparisons. An empty normally parsed list means no usable source was recorded. Most retained page excerpts date from early in the study. Later records support tracking URLs and titles only. Section~10 uses a fixed excerpt.

\begin{figure}[!htbp]\centering\renewcommand{\thefigure}{1}\includegraphics[width=\linewidth]{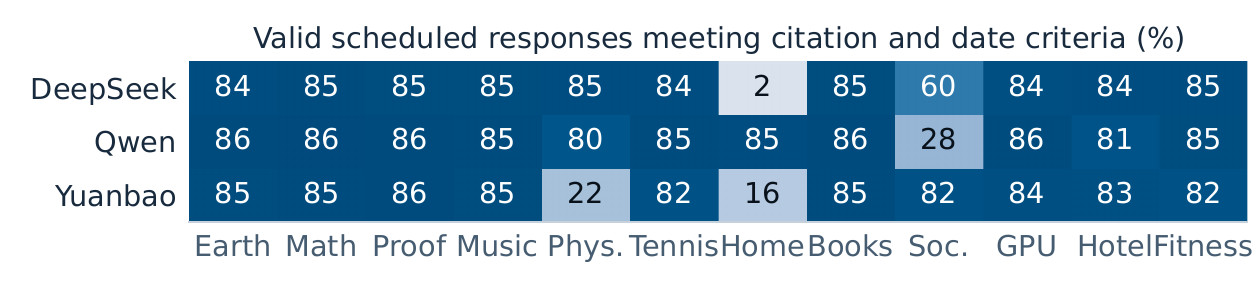}\caption{Each cell gives the fraction of valid scheduled responses for a platform and prompt with normal parsing and eligible dates. Eligible lists may be empty.}\end{figure}

Availability varies widely by prompt within platforms. Pooling all available citations for the nine prompts expected to involve web search would weight prompts differently across platforms.

For example, we can count how many Qwen responses mention a night-light each month (Section~6.6) even when their citation lists are incomplete. Comparisons of sources use only records that meet the citation criteria. Empty lists enter citation counts. URL overlap requires at least one normalizable URL per response. A response with other usable pages can serve as a comparison when the focal page is absent. Partial parses for the household prompt accounted for 666/758 DeepSeek, 25/767 Qwen, and 619/741 Yuanbao responses. We therefore omit cross-platform comparisons of household source coverage.

\Needspace{6\baselineskip}\phantomsection\addcontentsline{toc}{subsection}{3.6  Data freeze and recomputation}
\subsection*{3.6\quad Data freeze and recomputation}

Before freezing the dataset, we recorded the technical status of each run and the reason for any exclusion. Excluded responses leave gaps in the time series. Run identifiers link text, citations, and bold spans. We reapplied the R3 extraction rules to the three list prompts on a copy of Q2 and retained the frozen domain classification.

\Needspace{10\baselineskip}\phantomsection\addcontentsline{toc}{section}{4  Methods}
\section*{4\quad Methods}

\Needspace{6\baselineskip}\phantomsection\addcontentsline{toc}{subsection}{4.1  Time grid and common starts}
\subsection*{4.1\quad Time grid and common starts}

We index slots from 0 to 7 beginning at 01:00. With d days since the first date and slot j, the index is $8d+j$. A difference of one represents three hours, including 22:00 to 01:00 the next day. Within-day comparisons separately require the same calendar date.

We call the response held fixed across lags the anchor. In forward comparisons, the anchor is the starting response. From each observed start, we look forward 3, 6, 9, 12, 15, 18, and 21 hours and 1, 2, 3, 7, 14, 21, 28, 42, 56, and 70 days. Missing targets receive no nearest-time substitutes. The 17 lags yield 377,604 pairs. A start can contribute 17 pairs and an endpoint can pair with multiple starts.

\begin{table}[!htbp]\centering
\renewcommand{\thetable}{4}
\caption{Common starts required for each comparison}
\small
\begin{tabular}{@{}p{128.910pt}p{253.523pt}p{47.267pt}@{}}\toprule
\raggedright\bfseries Comparison & \raggedright\bfseries Records required together & \raggedright\bfseries Starts \tabularnewline\midrule
\raggedright Full curve & \raggedright Start and all 17 endpoints on one platform & \raggedright 3,692 \tabularnewline
\raggedright Long-lag check & \raggedright 3 h and 1, 7, 28, 56, 70 days & \raggedright 5,891 \tabularnewline
\raggedright Short and medium lags & \raggedright 3 h and 1, 7, 28 days & \raggedright 16,083 \tabularnewline
\raggedright Shared across platforms & \raggedright Start and 1-, 7-, 28-day endpoints on all three & \raggedright 3,572 \tabularnewline
\raggedright Citations and emphasis & \raggedright Nine prompts, URLs and bold spans for all four short and medium lags & \raggedright 5,370 \tabularnewline
\raggedright Joint layers & \raggedright Previous row restricted to list prompts with entities in all four pairs & \raggedright 1,823 \tabularnewline
\bottomrule\end{tabular}\end{table}

The first three and last two rows count platform–prompt–time combinations. Row four counts prompt–time combinations containing all three platforms. Each row draws separately from the same grid.

\Needspace{6\baselineskip}\phantomsection\addcontentsline{toc}{subsection}{4.2  Aggregating a curve}
\subsection*{4.2\quad Aggregating a curve}

After alignment, we average available pairs within platform, prompt, start date, and lag. We then weight start dates equally within each prompt and give each estimable platform–prompt combination equal weight across prompts. For layers with only three prompts we also give individual results. Counts, event rates, and correlations have separate denominators. Table~7 first subtracts one-week from four-week values within matched prompt-days, then applies these averages. Reverse comparisons use common end dates.

\Needspace{6\baselineskip}\phantomsection\addcontentsline{toc}{subsection}{4.3  Identifying repetition}
\subsection*{4.3\quad Identifying repetition}

Raw length after HTML tag removal serves as a formatting diagnostic. Our main length L counts normalized text after removing image links, URLs, numeric citations, and markers such as [citation:number]. Interface text such as recommendations and card titles remains. The length gap $D=\lvert\ln(L_2/L_1)\rvert$ is symmetric, and $\exp(D)$ recovers the longer-to-shorter ratio. To compare hours, we center log length within each complete prompt-day. We define the deviation in log points as $100\times(\ln L-\text{mean }\ln L\text{ across the eight responses})$.

For nonempty sets X and Y, Jaccard overlap is $J=\lvert X\cap Y\rvert/\lvert X\cup Y\rvert$. We leave J undefined if either set is empty. After stripping URLs and bracketed numeric references, we retain basic Chinese characters, English letters, and digits, lowercase English, and collect distinct contiguous 12-character strings in sliding windows. This measure responds to paraphrase, synonyms, and length differences. We measure literal reuse separately from membership, order, and singer–song pairs. Fixed rules locate each match in the text without dependence on embedding versions, tokenization, or similarity thresholds. We check the main 12-character results at 8 and 18 characters. Embeddings would address semantic similarity after paraphrase. Our question concerns recurrence of specific wording.

We use boldface as an observable indicator of emphasis. We extract the text between paired double asterisks, keeping only spans of 1–25 characters that contain neither a line break nor an internal asterisk. We then strip leading numbers, whitespace, and punctuation at the edges. We compare both the set of bold spans and the set of ordered pairs of consecutive bold spans. Density counts every occurrence per thousand characters, including repeats.

For list prompts we identify names or concepts and aliases, then reconstruct order by paragraph. Explicit ranks take ascending numerical order even in countdowns. Ties and unnumbered items follow appearance. We concatenate lists in display order, keep the first occurrence of each item, and include lists labeled “in no particular order.” The first listed item (the list leader) starts this sequence. First mention is the earliest text match. We separately identify No. 1 within a single complete numbered top ten (Appendix~A).

Consider “Fish Leong, Terry Lin, Sandy Lam” followed by “Terry Lin, Fish Leong, Sandy Lam.” Both intersection and union contain three names, so $J=1$. The first two swap places and the third stays put. Rewriting every profile while keeping all three names also gives $J=1$ for names, even if 12-character overlap approaches zero.

\begin{table}[!htbp]\centering
\renewcommand{\thetable}{5}
\caption{Measures and units of observation}
\small
\begin{tabular}{@{}p{81.643pt}p{184.771pt}p{163.286pt}@{}}\toprule
\raggedright\bfseries Feature & \raggedright\bfseries Unit & \raggedright\bfseries What changes? \tabularnewline\midrule
\raggedright Text & \raggedright Distinct contiguous strings & \raggedright Wording fails to recur verbatim \tabularnewline
\raggedright Emphasis & \raggedright Spans and adjacent pairs & \raggedright Emphasized item or sequence \tabularnewline
\raggedright Membership & \raggedright Distinct listed entities & \raggedright An entity enters or leaves \tabularnewline
\raggedright First mention & \raggedright Earliest match anywhere & \raggedright First entity mentioned \tabularnewline
\raggedright List leader & \raggedright Rank, then appearance if unnumbered & \raggedright First listed item \tabularnewline
\raggedright No. 1 & \raggedright Top rank on complete numbered list & \raggedright Explicit winner \tabularnewline
\raggedright Sources & \raggedright Type, domain, URL & \raggedright Source at the specified level \tabularnewline
\bottomrule\end{tabular}\end{table}

\Needspace{6\baselineskip}\phantomsection\addcontentsline{toc}{subsection}{4.4  Scales and baselines}
\subsection*{4.4\quad Scales and baselines}

Replacing one character can alter up to 12 overlapping strings while leaving names untouched. Subtracting overlap percentages across layers would mix units. Alongside raw measures we report ratios to each measure’s own three-hour value on aligned samples.

\Needspace{6\baselineskip}\phantomsection\addcontentsline{toc}{subsection}{4.5  Source appearance, exit, and return}
\subsection*{4.5\quad Source appearance, exit, and return}

Within platform and prompt we collapse duplicate normalized URLs per response. Daily composition counts a URL once per day across all eight runs. For position analyses we retain its first position in the original list. A page present in all eight runs contributes eight response appearances, one URL-day, and one day of presence in the week.

A URL present today and yesterday continues. One present today, absent yesterday, and seen earlier returns. All others today are first observations relative to available history. We skip comparisons when yesterday had no eligible response.

\Needspace{6\baselineskip}\phantomsection\addcontentsline{toc}{subsection}{4.6  Recurrence one to four weeks later}
\subsection*{4.6\quad Recurrence one to four weeks later}

The first of five baseline weeks began on 25 September, after the period of erroneous capture. Four more began at seven-day intervals. The last began on 23 October, with follow-up through 26 November. Each platform–prompt combination must have at least one eligible run on each of 35 consecutive days. We group URLs by the number of distinct days on which they appeared during the baseline week (1, 2–4, or 5–7).

The denominator counts distinct baseline URLs in a group. The numerator counts those seen at least once in the target week. A page absent in week two but present in week four counts in week four. A URL can enter multiple baseline weeks.

\Needspace{6\baselineskip}\phantomsection\addcontentsline{toc}{subsection}{4.7  Simultaneous agreement across platforms}
\subsection*{4.7\quad Simultaneous agreement across platforms}

When all three platforms yield an identifiable first listed item for a prompt and time, we record whether all three agree, exactly two agree, or all differ. For each item we multiply its three platform-specific daily frequencies among these slots and sum across items. This gives the probability of unanimous agreement under independent daily draws. We multiply each day’s probability by the number of shared slots that day and sum across days. The result is the expected number of slots with unanimous agreement if each platform retains its daily frequencies but the three platforms select their leaders independently. Full-period frequencies provide a second baseline.

\Needspace{6\baselineskip}\phantomsection\addcontentsline{toc}{subsection}{4.8  Uncertainty}
\subsection*{4.8\quad Uncertainty}

For Figure~5 and Tables 6 and 7 we synchronously resample moving blocks of seven consecutive calendar days \cite{ref6} on each analysis calendar. We preserve gaps, concatenate to the original length, and take the 2.5th and 97.5th percentiles over 5,000 replicates. Of 103 $-$ 28 = 75 possible start dates, 46 and 64 have eligible starts in Tables 6 and 7, respectively. Hour comparisons resample the 103-day calendar, with at least one complete shared prompt on 81 days. Seven-day blocks cannot fully preserve shared endpoints across weeks. Appendix~E checks 28- and 35-day blocks. Intervals describe sensitivity to sampled dates, with no assumption of exact long-run coverage under nonstationarity.

\Needspace{10\baselineskip}\phantomsection\addcontentsline{toc}{section}{5  From three hours to seventy days}
\section*{5\quad From three hours to seventy days}

\Needspace{6\baselineskip}\phantomsection\addcontentsline{toc}{subsection}{5.1  Seventeen follow-ups from the same start}
\subsection*{5.1\quad Seventeen follow-ups from the same start}

A complete curve requires a starting response and 17 follow-ups. The 3,692 qualifying starts span all 36 platform–prompt combinations. With the final endpoint 70 days later, starts necessarily fall within the first 33 calendar days. Each line follows a fixed pool of starting responses.

\begin{figure}[!htbp]\centering\renewcommand{\thefigure}{2}\includegraphics[width=\linewidth]{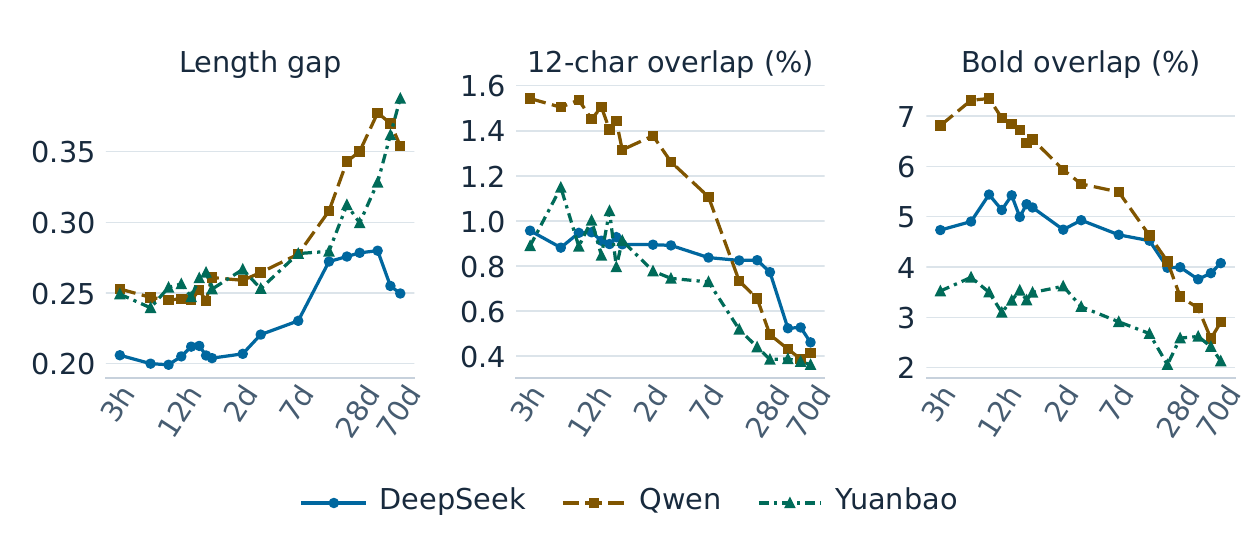}\caption{Complete starts on a base-2 logarithmic lag axis (h, hours; d, days). Text and bold overlap use their respective nonempty sets. Lines connect observed lags only.}\end{figure}

The mean absolute log length gap was 0.236 at 3 hours and 0.239 at 24 hours, rising to 0.262 at one week, 0.309 at four weeks, and 0.330 at ten weeks. Curve shapes differ by platform. Section~11.5 separates calendar periods containing long-lag endpoints.

Mean 12-character overlap fell from 1.13\% at 3 hours to 1.04\% at one day, then to 0.89\%, 0.55\%, and 0.41\% at one, four, and ten weeks. Minor edits can remove several adjacent matches.

Requiring only six endpoints increases the sample to 5,891 starts. Already at 3 hours, 1,790 pairs shared no 12-character string. This rose to 2,963 at four weeks and 3,441 at ten weeks. Both later medians are zero, but the means and zero shares distinguish them.

Requiring comparable bold spans at all 17 lags leaves 2,844 starts. Bold overlap was 5.05\%, 3.21\%, and 2.93\% at 3 hours, four weeks, and ten weeks.

\Needspace{6\baselineskip}\phantomsection\addcontentsline{toc}{subsection}{5.2  Five measures on the same responses}
\subsection*{5.2\quad Five measures on the same responses}

For the three list prompts, we require extractable bold spans, entities, and normalized URLs at the start and all four follow-ups. We obtain 1,823 within-platform starts across eight combinations. Yuanbao physics did not meet the joint criteria. All five measures use identical pairs.

\begin{figure}[!htbp]\centering\renewcommand{\thefigure}{3}\includegraphics[width=\linewidth]{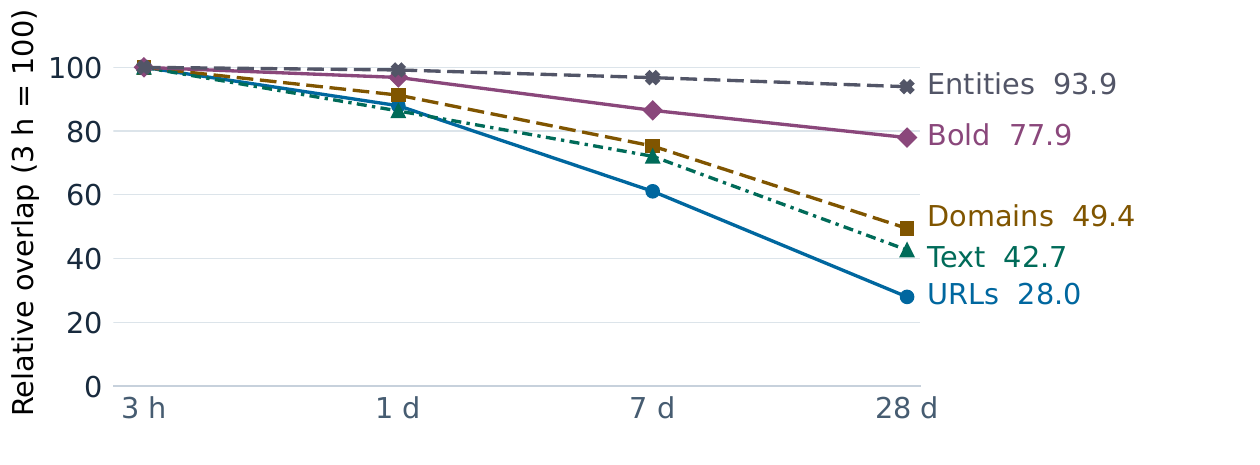}\caption{Mean overlap at each lag divided by its three-hour mean and multiplied by 100. Lags are equally spaced. Labels on the right give four-week relative levels. Colors and symbols distinguish measures.}\end{figure}

\begin{table}[!htbp]\centering
\renewcommand{\thetable}{6}
\caption{Five overlap measures and change rates for first mention and first listed item at common starts}
\small
\begin{tabular}{@{}p{27.629pt}p{51.311pt}p{39.470pt}p{39.470pt}p{51.311pt}p{39.470pt}p{67.099pt}p{78.940pt}@{}}\toprule
\raggedright\bfseries Lag & \centering\bfseries Entities & \centering\bfseries Bold & \centering\bfseries Text & \centering\bfseries Domains & \centering\bfseries URLs & \centering\bfseries Mention changed & \centering\bfseries List leader changed \tabularnewline\midrule
\raggedright 3 h & \centering 59.88\% & \centering 10.28\% & \centering 1.37\% & \centering 37.93\% & \centering 28.43\% & \centering 38.49\% & \centering 36.27\% \tabularnewline
\raggedright 1 d & \centering 59.39\% & \centering 9.96\% & \centering 1.18\% & \centering 34.62\% & \centering 25.01\% & \centering 40.72\% & \centering 37.87\% \tabularnewline
\raggedright 7 d & \centering 57.94\% & \centering 8.89\% & \centering 0.99\% & \centering 28.56\% & \centering 17.37\% & \centering 46.03\% & \centering 45.38\% \tabularnewline
\raggedright 28 d & \centering 56.24\% & \centering 8.02\% & \centering 0.58\% & \centering 18.76\% & \centering 7.95\% & \centering 54.10\% & \centering 51.95\% \tabularnewline
\bottomrule\end{tabular}\end{table}

At four weeks entity overlap retained about 94\% of its three-hour level, URL overlap about 28\%, and domain overlap nearly half. A site may keep publishing new stories about the same people, and multiple sites may cover the same players. Either pattern could preserve names as links change.

Across 1,823 starts on 46 dates, entity overlap fell 3.64 percentage points (pp) and the list leader change rate rose 15.69 pp from three hours to four weeks. Seven-day block 95\% intervals were [$-$5.66, $-$1.81] and [6.20, 22.46] pp. Both directions held with 28- and 35-day blocks (Table~E3).

From one to four weeks, entity overlap fell 1.71 pp. The seven-day interval includes zero, while both longer blocks yield upper limits just below zero. Evidence for this contrast depends on date sampling.

\Needspace{6\baselineskip}\phantomsection\addcontentsline{toc}{subsubsection}{5.2.1  Over what time window do the same entities recur?}
\subsubsection*{5.2.1\quad Over what time window do the same entities recur?}

We fix each starting response and draw alternative endpoints from the same platform, prompt, and lag sample. Full-period re-pairing allows different months. Local alternatives fall within seven days, three days, or the same day as the actual endpoint. We average over eligible alternatives for each start and aggregate with Table~6 weights. The broadest baseline preserves typical combinations of entities for that prompt. The narrowest also preserves the endpoint day’s environment.

\begin{figure}[!htbp]\centering\renewcommand{\thefigure}{4}\includegraphics[width=\linewidth]{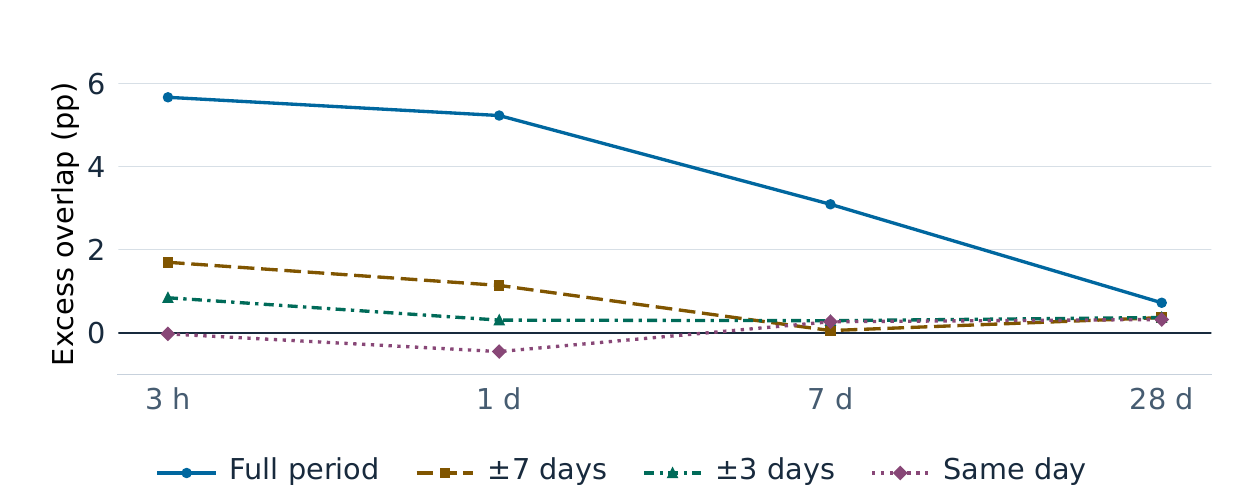}\caption{Observed entity overlap minus expected overlap under re-pairing. Zero denotes equality. We recompute observed values for starts with eligible alternatives in each comparison. Local alternatives exclude both original responses. Appendix~C reports denominators.}\end{figure}

At three hours, observed entity overlap was 59.88\%, exceeding full-period expectations by 5.67 pp. The gap narrowed to 1.70 pp within seven days and to $-$0.02 pp among the 1,790 starts with alternatives at other hours on the same day.

Little of the excess over a cross-month pool survives a same-day comparison. Other hours that day may themselves be close to the start. This comparison measures excess overlap at a specified time relative to nearby times. Shared events, product state, and short-term dependence remain intertwined.

\Needspace{6\baselineskip}\phantomsection\addcontentsline{toc}{subsection}{5.3  Within-day variation and time of day}
\subsection*{5.3\quad Within-day variation and time of day}

Of 3,708 possible platform–prompt–days, 2,838 had eight valid responses, yielding 79,464 within-day pairs. Requiring completeness across all three platforms leaves 641 prompt-days on 81 dates and 53,844 pairs.

On these shared days, mean within-day absolute log length gaps were 0.209 for DeepSeek, 0.246 for Qwen, and 0.255 for Yuanbao. Comparing each response with the geometric mean length for its prompt and day lets us ask whether answers tend to be longer at particular hours.

\begin{figure}[!htbp]\centering\renewcommand{\thefigure}{5}\includegraphics[width=\linewidth]{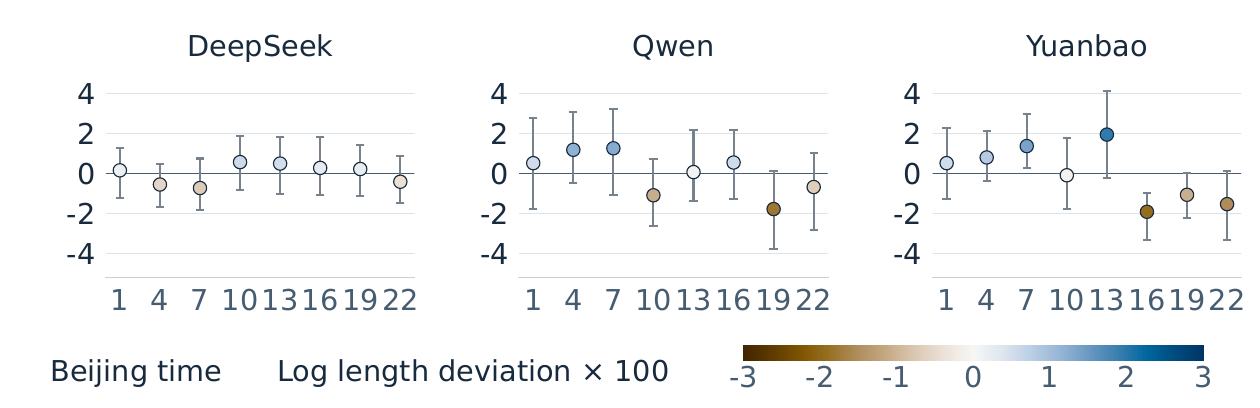}\caption{Relative length on 641 shared prompt-days with eight responses per platform across 81 dates. Points average dates within prompts, then weight the 12 prompts equally. Vertical lines show 95\% moving-block percentile intervals. Zero marks the daily geometric mean. Darker brown indicates shorter answers and darker blue longer ones.}\end{figure}

On every platform, the absolute mean deviation at each of the eight hours was below 2 log points (100 times the difference in natural logs). Yuanbao estimates at 07:00 and 16:00 were +1.37 and $-$1.92, with pointwise intervals excluding zero.

Accounting jointly for 24 estimates, all intervals include zero (Appendix~E). Two answers on a day can differ appreciably in length without sufficient evidence for a recurring peak hour.

On 56 days all three platforms supplied eight responses to the singers prompt. Comparing all pairs within each day, mean daily list leader change rates were 49.9\%, 57.7\%, and 57.4\% for DeepSeek, Qwen, and Yuanbao.

\Needspace{6\baselineskip}\phantomsection\addcontentsline{toc}{subsection}{5.4  Aligning platforms in time}
\subsection*{5.4\quad Aligning platforms in time}

At 1, 7, and 28 days, 25,648, 24,149, and 18,660 pairs were available, respectively (68,457 total). Requiring all three platforms and lags leaves 3,572 starts across 64 dates. Each contributes nine pairs, for 32,148 in total.

\begin{figure}[!htbp]\centering\renewcommand{\thefigure}{6}\includegraphics[width=\linewidth]{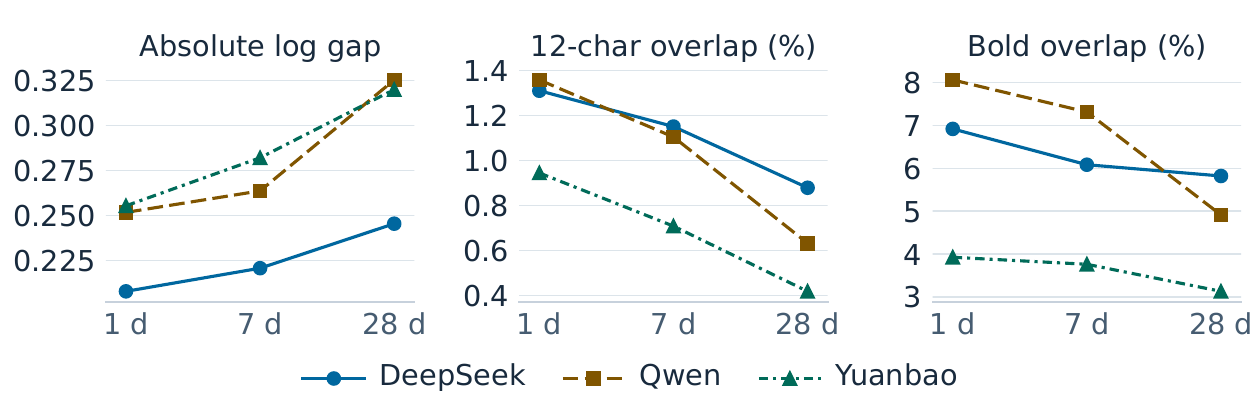}\caption{Three measures at common starts. Higher values indicate larger length gaps on the left and greater overlap in the middle and right panels. The three lags are equally spaced. The right panel requires usable bold spans at both ends.}\end{figure}

\begin{table}[!htbp]\centering
\renewcommand{\thetable}{7}
\caption{Paired daily differences, four weeks minus one week. Parentheses give 95\% date-block intervals. Overlap changes are in percentage points.}
\small
\begin{tabular}{@{}p{77.346pt}p{171.880pt}p{180.474pt}@{}}\toprule
\raggedright\bfseries Platform & \centering\bfseries Increase in length gap & \centering\bfseries Change in text overlap (pp) \tabularnewline\midrule
\raggedright DeepSeek & \centering 0.0247 [$-$0.0002, 0.0476] & \centering $-$0.272 [$-$0.443, $-$0.130] \tabularnewline
\raggedright Qwen & \centering 0.0617 [0.0340, 0.0785] & \centering $-$0.472 [$-$0.535, $-$0.346] \tabularnewline
\raggedright Yuanbao & \centering 0.0379 [0.0129, 0.0570] & \centering $-$0.290 [$-$0.393, $-$0.205] \tabularnewline
\bottomrule\end{tabular}\end{table}

For Qwen, text overlap fell from 1.10\% at one week to 0.63\% at four weeks, and the length gap rose from 0.264 to 0.325. For Table~7, we first compute differences within matched prompt-days, then average equally over dates and finally over prompts.

Length gaps widened in 30 of 36 platform–prompt combinations and text overlap fell in 34. The DeepSeek interval for the increase in length gap includes zero. All three text intervals lie below zero.

\Needspace{6\baselineskip}\phantomsection\addcontentsline{toc}{subsection}{5.5  Looking back from a common endpoint}
\subsection*{5.5\quad Looking back from a common endpoint}

Seven days after an August answer it may still be summer. Seventy days later it is autumn. Fixing the start keeps the prompt and starting response constant but assigns later endpoints to longer lags. We therefore pair each endpoint with same-hour records 1, 7, and 28 days earlier. The three platforms share 3,926 endpoints across 66 dates, yielding 35,334 pairs.

\begin{table}[!htbp]\centering
\renewcommand{\thetable}{8}
\caption{Four weeks minus one week. Length columns show changes in absolute log gaps. Text columns show overlap changes in percentage points.}
\small
\begin{tabular}{@{}p{53.506pt}p{98.780pt}p{90.549pt}p{90.549pt}p{82.317pt}@{}}\toprule
\raggedright\bfseries Platform & \centering\bfseries Length, fixed start & \centering\bfseries Length, fixed end & \centering\bfseries Text, fixed start & \centering\bfseries Text, fixed end \tabularnewline\midrule
\raggedright DeepSeek & \centering 0.025 & \centering 0.021 & \centering $-$0.272 & \centering $-$0.409 \tabularnewline
\raggedright Qwen & \centering 0.062 & \centering 0.043 & \centering $-$0.472 & \centering $-$0.352 \tabularnewline
\raggedright Yuanbao & \centering 0.038 & \centering 0.045 & \centering $-$0.290 & \centering $-$0.344 \tabularnewline
\bottomrule\end{tabular}\end{table}

In both directions all three platforms show lower text overlap at four weeks. Fixing endpoints reduces the decline for Qwen and increases it for DeepSeek. The decline appears under both designs, but its magnitude depends on whether we hold the start or the end fixed.

The two designs draw on the same responses, so they do not provide independent replications. Since lag equals end date minus start date, unrestricted start and end date fixed effects would absorb a linear lag term. We examine observed contrasts by switching anchors and segmenting dates, leaving calendar-independent effects unidentified.

Section~11.5 examines three specific boundaries. Even when both observations precede a boundary, a longer lag can change the months represented.

\Needspace{10\baselineskip}\phantomsection\addcontentsline{toc}{section}{6  Length, emphasis, and answer structure}
\section*{6\quad Length, emphasis, and answer structure}

\Needspace{6\baselineskip}\phantomsection\addcontentsline{toc}{subsection}{6.1  How much text surrounds the same amount of boldface?}
\subsection*{6.1\quad How much text surrounds the same amount of boldface?}

For each scheduled response we compute normalized length, bold span count, and bold spans per thousand characters, then take separate medians.

\begin{table}[!htbp]\centering
\renewcommand{\thetable}{9}
\caption{Length and boldface in scheduled responses}
\small
\begin{tabular}{@{}p{70.669pt}p{66.512pt}p{91.454pt}p{74.826pt}p{112.239pt}@{}}\toprule
\raggedright\bfseries Platform & \centering\bfseries Responses & \centering\bfseries Median length (characters) & \centering\bfseries Median bold span count & \centering\bfseries Median bold spans per 1,000 characters \tabularnewline\midrule
\raggedright DeepSeek & \centering 9,102 & \centering 892 & \centering 14 & \centering 14.74 \tabularnewline
\raggedright Qwen & \centering 9,216 & \centering 841 & \centering 12 & \centering 12.90 \tabularnewline
\raggedright Yuanbao & \centering 8,985 & \centering 968 & \centering 15 & \centering 15.91 \tabularnewline
\bottomrule\end{tabular}\end{table}

Qwen had the shortest answers and fewest bold spans. Even after adjusting for length, Qwen used about three fewer bold spans per thousand characters than Yuanbao.

\begin{figure}[!htbp]\centering\renewcommand{\thefigure}{7}\includegraphics[width=\linewidth]{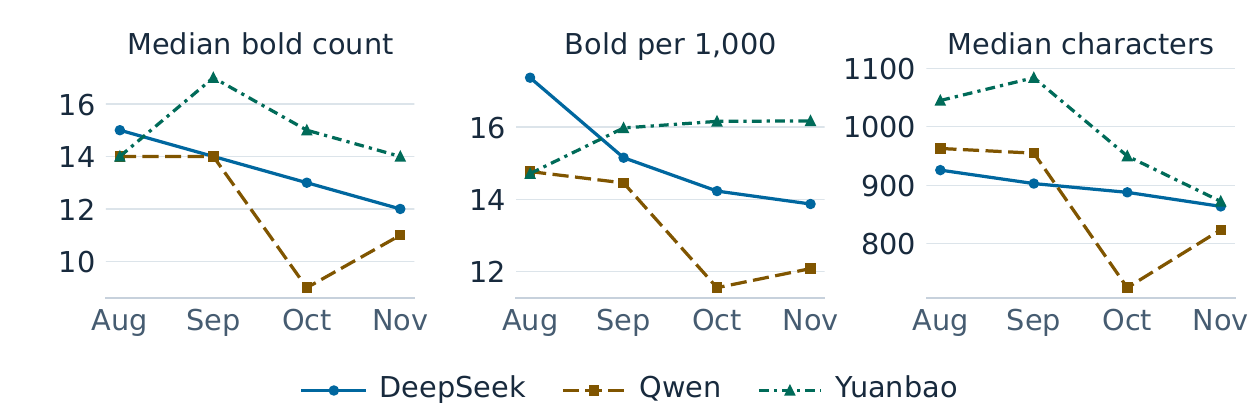}\caption{Monthly response medians. August and November are partial months. Panels show counts, density, and character length on different scales.}\end{figure}

Bold counts reflect both length and formatting. Removing explanations while keeping paragraph headings increases density even if the emphasized content stays the same.

\Needspace{6\baselineskip}\phantomsection\addcontentsline{toc}{subsection}{6.2  What got shorter in mid-November?}
\subsection*{6.2\quad What got shorter in mid-November?}

For each prompt we divide the daily median length by the median of its daily medians. This puts mathematical proofs and graphics card recommendations on a comparable scale for tracking platform changes. Lines show daily medians across prompts, with shading for the interquartile range.

\begin{figure}[!htbp]\centering\renewcommand{\thefigure}{8}\includegraphics[width=\linewidth]{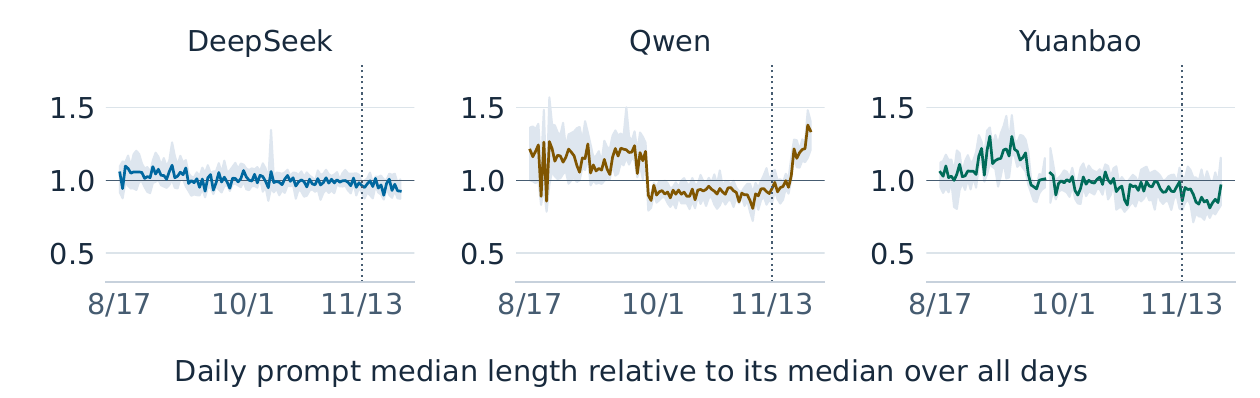}\caption{Daily normalized length. The dashed line marks 13 November, selected from changes in raw record length.}\end{figure}

Around 13 November, DeepSeek switched from visible links to bracketed citation markers. After removing both types of markers using the same rules in both periods, we found that median length fell by only 17.5 characters from 6–12 November to 13–19 November.

\begin{table}[!htbp]\centering
\renewcommand{\thetable}{10}
\caption{Response medians in two seven-day windows around 13 November}
\small
\begin{tabular}{@{}p{66.512pt}p{78.983pt}p{78.983pt}p{78.983pt}p{112.239pt}@{}}\toprule
\raggedright\bfseries Platform & \centering\bfseries Median length before & \centering\bfseries Median length after & \centering\bfseries Median bold span count & \centering\bfseries Median bold spans per 1,000 characters \tabularnewline\midrule
\raggedright DeepSeek & \centering 885.0 & \centering 867.5 & \centering 12 $\rightarrow$ 12 & \centering 13.97 $\rightarrow$ 14.14 \tabularnewline
\raggedright Qwen & \centering 708.5 & \centering 775.5 & \centering 7 $\rightarrow$ 10 & \centering 10.60 $\rightarrow$ 12.07 \tabularnewline
\raggedright Yuanbao & \centering 892.0 & \centering 844.0 & \centering 14 $\rightarrow$ 13 & \centering 16.17 $\rightarrow$ 15.90 \tabularnewline
\bottomrule\end{tabular}\end{table}

DeepSeek’s median remained at 12 bold spans per response. Section~11.3 compares long-lag pairs crossing this date with links retained and removed.

\Needspace{6\baselineskip}\phantomsection\addcontentsline{toc}{subsection}{6.3  Frequent emphasis and one-off expressions}
\subsection*{6.3\quad Frequent emphasis and one-off expressions}

Within each platform and prompt we merge identical normalized bold spans across scheduled responses. A span repeated in one response counts once toward response coverage. We count a span as the first bold span only if it came first in the original extraction.

\begin{table}[!htbp]\centering
\renewcommand{\thetable}{11}
\caption{Recurrence of bold spans within prompts}
\small
\begin{tabular}{@{}p{68.689pt}p{126.810pt}p{116.243pt}p{110.959pt}@{}}\toprule
\raggedright\bfseries Platform & \centering\bfseries Distinct prompt–span pairs & \centering\bfseries One response only & \centering\bfseries At least 50 days \tabularnewline\midrule
\raggedright DeepSeek & \centering 51,228 & \centering 41,554 & \centering 117 \tabularnewline
\raggedright Qwen & \centering 33,910 & \centering 25,970 & \centering 106 \tabularnewline
\raggedright Yuanbao & \centering 65,496 & \centering 54,502 & \centering 112 \tabularnewline
\bottomrule\end{tabular}\end{table}

On each platform more than three quarters of prompt-specific spans appeared in just one response. A few persisted throughout.

Of 769 DeepSeek graphics card responses, 742 featured “NVIDIA GeForce RTX 5090” as a complete bold span, covering all 103 days. It came first in 657 responses. On the singers prompt, “\zh{谢\allowbreak{}霆\allowbreak{}锋}” (Nicholas Tse) likewise covered all 103 days and appeared alone in bold in 624 responses, yet never occupied the first bold span. Persistent emphasis need not mean opening emphasis.

\Needspace{6\baselineskip}\phantomsection\addcontentsline{toc}{subsection}{6.4  Does “proof” precede “strengths”?}
\subsection*{6.4\quad Does “proof” precede “strengths”?}

\begin{table}[!htbp]\centering
\renewcommand{\thetable}{12}
\caption{Responses containing specified consecutive bold sequences for the Pythagorean prompt. Ordinary text may intervene. Columns overlap. Qwen includes the extra 16:27 response on day one.}
\small
\begin{tabular}{@{}p{58.198pt}p{41.570pt}p{87.297pt}p{99.768pt}p{128.867pt}@{}}\toprule
\raggedright\bfseries Platform & \centering\bfseries Valid runs & \centering\bfseries Strengths $\rightarrow$ weaknesses & \centering\bfseries Proof $\rightarrow$ strengths $\rightarrow$ weaknesses & \centering\bfseries Two consecutive strengths $\rightarrow$ weaknesses pairs \tabularnewline\midrule
\raggedright DeepSeek & \centering 751 & \centering 563 & \centering 311 & \centering 7 \tabularnewline
\raggedright Qwen & \centering 764 & \centering 493 & \centering 10 & \centering 312 \tabularnewline
\raggedright Yuanbao & \centering 751 & \centering 515 & \centering 19 & \centering 406 \tabularnewline
\bottomrule\end{tabular}\end{table}

The prompt explicitly asks for strengths and weaknesses. All three platforms often bolded “\zh{优\allowbreak{}点}” (strengths) and “\zh{缺\allowbreak{}点}” (weaknesses). Their neighbors differed. DeepSeek more often preceded the pair with “\zh{证\allowbreak{}明}” (proof). The others more often repeated the two-part structure. We require exact cleaned phrases, so “\zh{方\allowbreak{}法\allowbreak{}的\allowbreak{}优\allowbreak{}点}” (strengths of the method) counts separately.

\Needspace{6\baselineskip}\phantomsection\addcontentsline{toc}{subsection}{6.5  When an entity reappears, is it still in bold?}
\subsection*{6.5\quad When an entity reappears, is it still in bold?}

For entities present in both responses, we search each eligible bold span for the contiguous canonical name. A match at only one end counts as a change in emphasis. Each shared entity in a response pair contributes one observation, so a pair can contribute several.

\begin{figure}[!htbp]\centering\renewcommand{\thefigure}{9}\includegraphics[width=\linewidth]{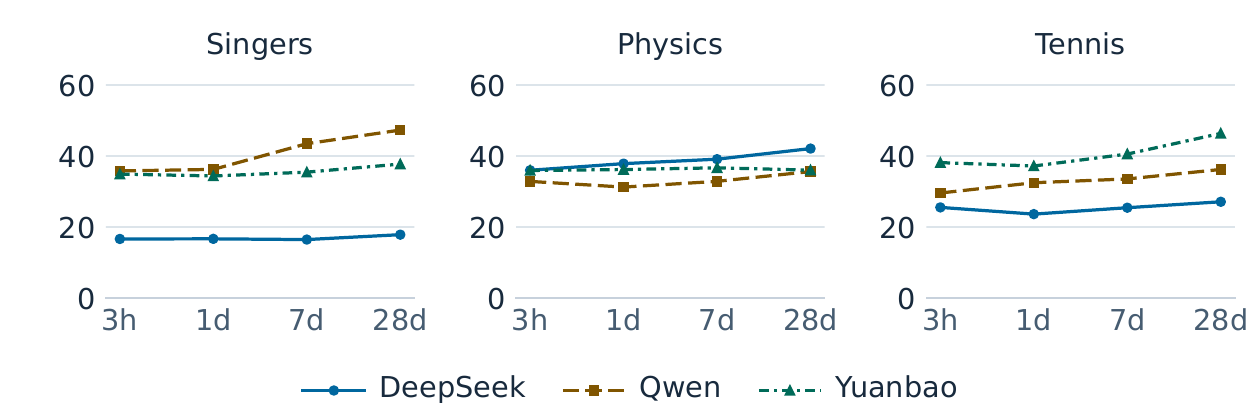}\caption{Percentage of shared entities changing bold status. Each prompt uses all comparable entities at each lag (h, hours; d, days). Mention detection accepts aliases. Bold matching requires canonical names.}\end{figure}

One week apart, 2,521/10,417 shared entities changed bold status on DeepSeek (24.2\%), compared with 5,331/14,129 on Qwen (37.7\%) and 4,868/12,934 on Yuanbao (37.6\%). The same person can stay on the list while their typographic prominence changes.

\Needspace{6\baselineskip}\phantomsection\addcontentsline{toc}{subsection}{6.6  A night-light in nearly every answer}
\subsection*{6.6\quad A night-light in nearly every answer}

Of 767 Qwen household recommendations, 734 mentioned “\zh{小\allowbreak{}夜\allowbreak{}灯}” (night-light). Even the more specific “\zh{感\allowbreak{}应\allowbreak{}小\allowbreak{}夜\allowbreak{}灯}” (sensor-activated night-light) appeared in 689.

\begin{table}[!htbp]\centering
\renewcommand{\thetable}{13}
\caption{Monthly Qwen household responses containing two literal strings}
\small
\begin{tabular}{@{}p{133.024pt}p{70.669pt}p{70.669pt}p{70.669pt}p{70.669pt}@{}}\toprule
\raggedright\bfseries Text string & \centering\bfseries Aug (79) & \centering\bfseries Sep (234) & \centering\bfseries Oct (245) & \centering\bfseries Nov (209) \tabularnewline\midrule
\raggedright Sensor-activated night-light & \centering 62 & \centering 217 & \centering 243 & \centering 167 \tabularnewline
\raggedright Electrostatic duster & \centering 11 & \centering 192 & \centering 178 & \centering 11 \tabularnewline
\bottomrule\end{tabular}\end{table}

In October, 243/245 responses mentioned the sensor-activated night-light and 147 bolded those five characters alone. The electrostatic duster (“\zh{静\allowbreak{}电\allowbreak{}除\allowbreak{}尘\allowbreak{}掸}”) appeared in 178 responses that month and just 11 in November. We selected both examples during early inspection. The first and last months are partial.

\Needspace{10\baselineskip}\phantomsection\addcontentsline{toc}{section}{7  Entity selection and ranking stability}
\section*{7\quad Entity selection and ranking stability}

\Needspace{6\baselineskip}\phantomsection\addcontentsline{toc}{subsection}{7.1  Same names, different leader}
\subsection*{7.1\quad Same names, different leader}

For singers, physics, and tennis, respectively, 318, 320, and 331 starts allow all three platforms to be compared at one day, one week, and four weeks. We follow explicit ranks when present and appearance otherwise, concatenating separate lists in display order.

\begin{figure}[!htbp]\centering\renewcommand{\thefigure}{10}\includegraphics[width=\linewidth]{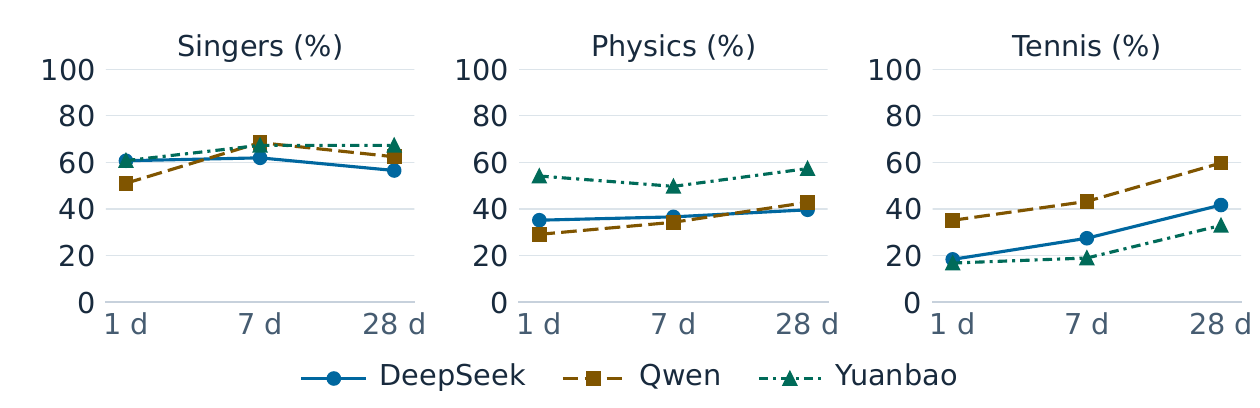}\caption{List leader change rates (\%) by prompt. Platforms share starts. Start dates receive equal weight.}\end{figure}

From one to four weeks, tennis leader change rates rose by 14.3, 16.5, and 14.0 pp across the three platforms. Estimates for singers fell slightly or barely changed, with all three intervals including zero (Appendix~E). Can the leader change even when membership is identical?

\begin{table}[!htbp]\centering
\renewcommand{\thetable}{14}
\caption{Each lag has 2,907 pairs. The last column uses all pairs and reports rank changes among shared entities explicitly numbered at both ends. For repeated numbering we use the first explicit value.}
\small
\begin{tabular}{@{}p{54.818pt}p{109.635pt}p{86.795pt}p{54.818pt}p{109.635pt}@{}}\toprule
\raggedright\bfseries Lag & \centering\bfseries Identical set of at least two & \centering\bfseries Leader changed & \centering\bfseries Rate & \centering\bfseries Rank changes / comparable \tabularnewline\midrule
\raggedright 1 d & \centering 241 & \centering 49 & \centering 20.3\% & \centering 3,318/7,257 \tabularnewline
\raggedright 7 d & \centering 208 & \centering 42 & \centering 20.2\% & \centering 3,441/7,072 \tabularnewline
\raggedright 28 d & \centering 185 & \centering 38 & \centering 20.5\% & \centering 3,542/6,795 \tabularnewline
\bottomrule\end{tabular}\end{table}

Pairs with identical membership declined from 241 to 185 as lag increased. Among the qualifying lists at each lag, roughly one in five changed leaders. This conditional sample varies with lag and addresses a different question from the common starts in Table~6.

\Needspace{6\baselineskip}\phantomsection\addcontentsline{toc}{subsection}{7.2  Do three platforms lead with the same person at the same time?}
\subsection*{7.2\quad Do three platforms lead with the same person at the same time?}

We compare first listed items at the same prompt and time, retaining only slots with identifiable leaders on all platforms.

\begin{table}[!htbp]\centering
\renewcommand{\thetable}{15}
\caption{Agreement on list leaders and expected counts under independent draws}
\small
\begin{tabular}{@{}p{56.238pt}p{40.170pt}p{48.204pt}p{48.204pt}p{44.187pt}p{84.357pt}p{80.340pt}@{}}\toprule
\raggedright\bfseries Prompt & \centering\bfseries Slots & \centering\bfseries All agree & \centering\bfseries Two agree & \centering\bfseries All differ & \centering\bfseries Expected, full period & \centering\bfseries Expected, same day \tabularnewline\midrule
\raggedright Singers & \centering 691 & \centering 8 & \centering 325 & \centering 358 & \centering 8.8 & \centering 9.0 \tabularnewline
\raggedright Physics & \centering 690 & \centering 270 & \centering 404 & \centering 16 & \centering 237.7 & \centering 262.8 \tabularnewline
\raggedright Tennis & \centering 698 & \centering 339 & \centering 337 & \centering 22 & \centering 213.4 & \centering 342.3 \tabularnewline
\bottomrule\end{tabular}\end{table}

The last two columns show how often all three platforms would agree if each independently drew a list leader from its own frequency distribution. In tennis, 339 of 698 slots showed unanimity. Full-period frequencies predict only 213.4 agreements. Preserving daily frequencies predicts 342.3.

The three platforms often concentrated on the same player on a given day. Agreement at the exact hour was close to the daily baseline. The singers prompt yielded just 8 unanimous slots out of 691.

\Needspace{6\baselineskip}\phantomsection\addcontentsline{toc}{subsection}{7.3  One player opens 67 consecutive responses}
\subsection*{7.3\quad One player opens 67 consecutive responses}

All 768 Qwen tennis responses mentioned Jannik Sinner and 425 mentioned him first. Of the 745 responses that mentioned Alexander Zverev, 735 included him in a list and 10 mentioned him only outside the lists. He was mentioned first in 204 responses.

From 28 September to 5 October, Sinner was the first mention in 60 consecutive responses. From 1 to 9 November, Zverev was both the first mention and the list leader for 67 consecutive responses spanning 198 hours.

\Needspace{6\baselineskip}\phantomsection\addcontentsline{toc}{subsection}{7.4  Who appears first and who ranks first?}
\subsection*{7.4\quad Who appears first and who ranks first?}

For singers we restrict the sample to normally parsed responses on eligible dates with usable URLs and identify single complete numbered top tens under Section~10.1. Table~16 compares explicit No. 1 with first mention and list leader. Agreement measures consistency between readings of the same response.

\begin{table}[!htbp]\centering
\renewcommand{\thetable}{16}
\caption{Agreement with explicit No. 1 under two reading rules}
\small
\begin{tabular}{@{}p{69.558pt}p{101.662pt}p{128.415pt}p{123.065pt}@{}}\toprule
\raggedright\bfseries Platform & \centering\bfseries Complete lists & \centering\bfseries First mention agrees & \centering\bfseries List leader agrees \tabularnewline\midrule
\raggedright DeepSeek & \centering 357 & \centering 318 & \centering 354 \tabularnewline
\raggedright Qwen & \centering 390 & \centering 381 & \centering 389 \tabularnewline
\raggedright Yuanbao & \centering 377 & \centering 326 & \centering 375 \tabularnewline
\bottomrule\end{tabular}\end{table}

In 51 of 377 Yuanbao lists the first singer mentioned differed from No. 1. Reading by list order reduced disagreements to 2. Opening remarks and countdowns from tenth place can separate these readings.

\begin{figure}[!htbp]\centering\renewcommand{\thefigure}{11}\includegraphics[width=\linewidth]{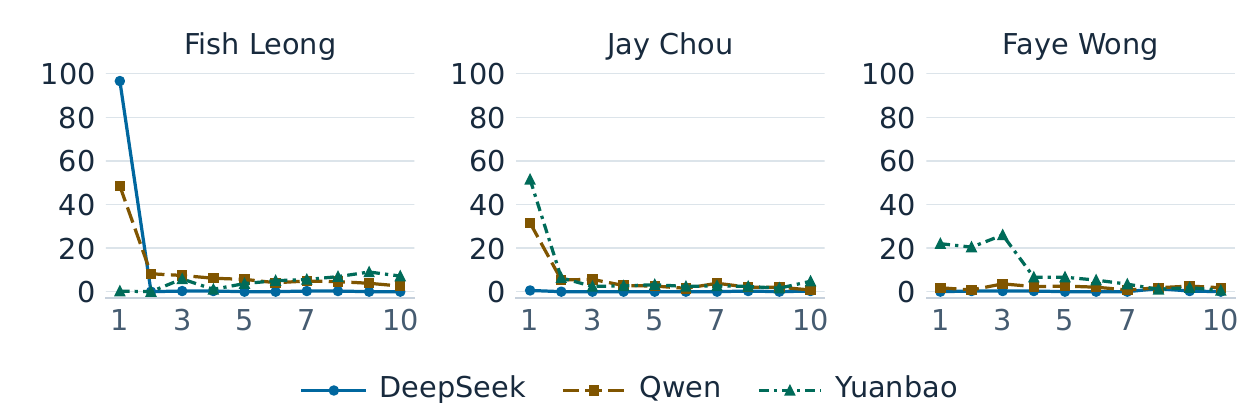}\caption{Explicit rank on the horizontal axis and percentage of a platform’s complete lists on the vertical axis. Absences contribute to no position, so percentages sum to the inclusion rate. Three singers illustrate the distinction between inclusion and rank.}\end{figure}

DeepSeek ranked Fish Leong first on 345 of 357 lists. Even with this concentration, first mention differed from No. 1 in 39 cases.

\Needspace{6\baselineskip}\phantomsection\addcontentsline{toc}{subsection}{7.5  Jay Chou on Qwen: more appearances, fewer first places}
\subsection*{7.5\quad Jay Chou on Qwen: more appearances, fewer first places}

\begin{figure}[!htbp]\centering\renewcommand{\thefigure}{12}\includegraphics[width=\linewidth]{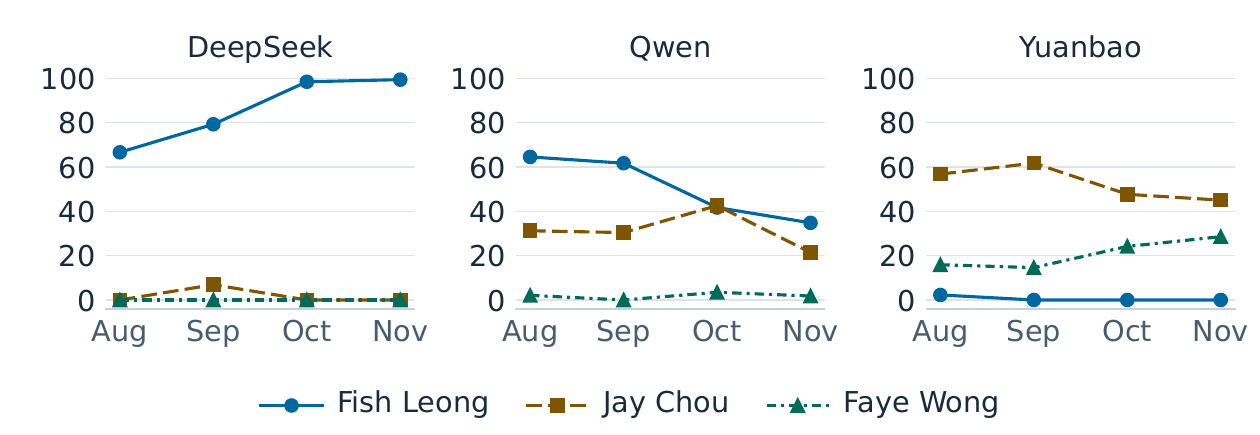}\caption{Percentage of monthly complete lists ranking each singer first, including lists that omit the focal retrospective. DeepSeek had only 9 lists in August and 29 in September, amplifying monthly fluctuations.}\end{figure}

Of 390 Qwen lists, 189 ranked Fish Leong first and 123 ranked Jay Chou first. Their relative positions varied by month.

\begin{table}[!htbp]\centering
\renewcommand{\thetable}{17}
\caption{Jay Chou and Fish Leong on complete Qwen lists}
\small
\begin{tabular}{@{}p{68.117pt}p{48.082pt}p{72.124pt}p{96.165pt}p{60.103pt}p{64.110pt}@{}}\toprule
\raggedright\bfseries Month & \centering\bfseries Lists & \centering\bfseries Chou included & \centering\bfseries Median rank if included & \centering\bfseries Chou No. 1 & \centering\bfseries Leong No. 1 \tabularnewline\midrule
\raggedright Aug & \centering 48 & \centering 19 & \centering 1 & \centering 15 & \centering 31 \tabularnewline
\raggedright Sep & \centering 115 & \centering 54 & \centering 1 & \centering 35 & \centering 71 \tabularnewline
\raggedright Oct & \centering 115 & \centering 69 & \centering 1 & \centering 49 & \centering 48 \tabularnewline
\raggedright Nov & \centering 112 & \centering 85 & \centering 3 & \centering 24 & \centering 39 \tabularnewline
\bottomrule\end{tabular}\end{table}

Chou’s inclusion rose from 60.0\% in October to 75.9\% in November. His share at No. 1 fell from 42.6\% to 21.4\%, and his median rank when included fell from first to third.

The variety of rankings also differed within a single month. In November, DeepSeek produced just 3 distinct orderings across 185 lists. Qwen produced 92 across 112 lists, and Yuanbao produced 90 across 91 lists.

\Needspace{6\baselineskip}\phantomsection\addcontentsline{toc}{subsection}{7.6  How many different singers rank first in a day?}
\subsection*{7.6\quad How many different singers rank first in a day?}

\begin{figure}[!htbp]\centering\renewcommand{\thefigure}{13}\includegraphics[width=\linewidth]{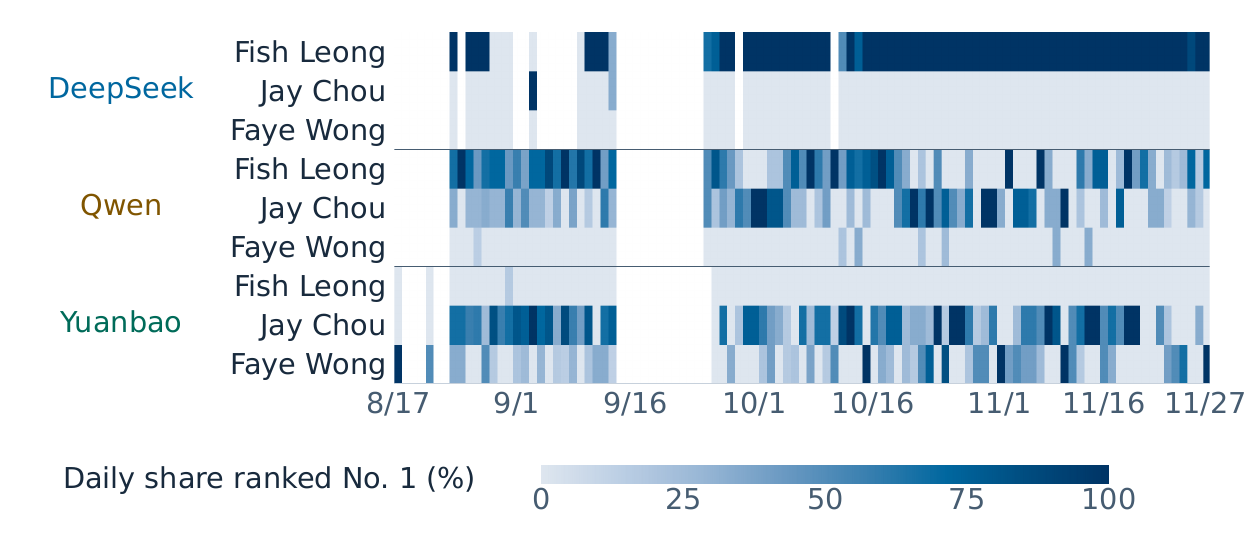}\caption{Each column is a calendar day. Within each platform the rows show Fish Leong, Jay Chou, and Faye Wong. White indicates no usable complete list. Pale blue indicates available lists but no first place for that singer. Darker blue indicates a higher daily share at No. 1. Other singers are omitted.}\end{figure}

The number of complete lists we could parse varied by day. We count distinct singers ranked first only on days with at least three lists.

\begin{table}[!htbp]\centering
\renewcommand{\thetable}{18}
\caption{Distinct singers ranked first within a day}
\small
\begin{tabular}{@{}p{68.406pt}p{126.289pt}p{63.144pt}p{63.144pt}p{94.716pt}@{}}\toprule
\raggedright\bfseries Platform & \centering\bfseries Days with at least three lists & \centering\bfseries One & \centering\bfseries Two & \centering\bfseries Three or more \tabularnewline\midrule
\raggedright DeepSeek & \centering 55 & \centering 50 & \centering 4 & \centering 1 \tabularnewline
\raggedright Qwen & \centering 76 & \centering 9 & \centering 41 & \centering 26 \tabularnewline
\raggedright Yuanbao & \centering 72 & \centering 8 & \centering 30 & \centering 34 \tabularnewline
\bottomrule\end{tabular}\end{table}

Table~18 measures within-day diversity at No. 1. Even on a day with a single winner, the remaining nine positions allow many permutations.

On 36 shared dates each platform supplied at least three complete lists. More than one singer ranked first on 3 of these days for DeepSeek, 32 for Qwen, and 31 for Yuanbao.

\Needspace{10\baselineskip}\phantomsection\addcontentsline{toc}{section}{8  Composition and turnover of cited sources}
\section*{8\quad Composition and turnover of cited sources}

\Needspace{6\baselineskip}\phantomsection\addcontentsline{toc}{subsection}{8.1  How many sources accompany an answer?}
\subsection*{8.1\quad How many sources accompany an answer?}

Across the nine prompts expected to involve web search, 15,042 scheduled responses met date and parsing criteria. We count citations per response, then collapse repeated pages, domains, and site types separately. An institution may publish several documents, while one story may appear under multiple domains.

\begin{table}[!htbp]\centering
\renewcommand{\thetable}{19}
\caption{Net citations and deduplicated counts for nine prompts}
\small
\begin{tabular}{@{}p{60.255pt}p{48.204pt}p{56.238pt}p{44.187pt}p{48.204pt}p{68.289pt}p{76.323pt}@{}}\toprule
\raggedright\bfseries Platform & \centering\bfseries Eligible runs & \centering\bfseries Net citations & \centering\bfseries Mean & \centering\bfseries Median & \centering\bfseries Median URLs & \centering\bfseries Median domains \tabularnewline\midrule
\raggedright DeepSeek & \centering 4,971 & \centering 73,257 & \centering 14.74 & \centering 14 & \centering 14 & \centering 10 \tabularnewline
\raggedright Qwen & \centering 5,399 & \centering 49,726 & \centering 9.21 & \centering 8 & \centering 8 & \centering 6 \tabularnewline
\raggedright Yuanbao & \centering 4,672 & \centering 64,882 & \centering 13.89 & \centering 13 & \centering 13 & \centering 11 \tabularnewline
\bottomrule\end{tabular}\end{table}

We found no usable URLs in 2 DeepSeek responses, 119 Qwen responses, and 4 Yuanbao responses. Empty lists enter list length summaries. URL overlap requires two nonempty lists.

\Needspace{6\baselineskip}\phantomsection\addcontentsline{toc}{subsection}{8.2  Concentration across pages and sites}
\subsection*{8.2\quad Concentration across pages and sites}

After deduplicating URLs within responses, we count the responses containing each URL within a platform and prompt. Dividing this count by the sum across URLs gives its share. The Herfindahl index sums squared shares. We repeat the calculation for domains deduplicated per response. Table~20 reports medians across nine prompts per platform.

\begin{table}[!htbp]\centering
\renewcommand{\thetable}{20}
\caption{Prompt-level URL and domain concentration}
\small
\begin{tabular}{@{}p{65.392pt}p{61.305pt}p{65.392pt}p{73.566pt}p{69.479pt}p{73.566pt}@{}}\toprule
\raggedright\bfseries Platform & \centering\bfseries Distinct URLs & \centering\bfseries Top URL share & \centering\bfseries URL Herfindahl index & \centering\bfseries Distinct domains & \centering\bfseries Top domain share \tabularnewline\midrule
\raggedright DeepSeek & \centering 1,283 & \centering 3.8\% & \centering 0.007 & \centering 450 & \centering 6.0\% \tabularnewline
\raggedright Qwen & \centering 822 & \centering 5.0\% & \centering 0.012 & \centering 184 & \centering 11.4\% \tabularnewline
\raggedright Yuanbao & \centering 2,600 & \centering 2.9\% & \centering 0.003 & \centering 590 & \centering 4.7\% \tabularnewline
\bottomrule\end{tabular}\end{table}

Domain shares combine pages from the same site. A site may recur while supplying a different article every day.

\Needspace{6\baselineskip}\phantomsection\addcontentsline{toc}{subsection}{8.3  Which types of sites keep appearing?}
\subsection*{8.3\quad Which types of sites keep appearing?}

Coverage counts responses. Three portal links in one response count once for portals. A response may include portals, specialist media, and institutional sites, so coverage rates can sum to more than 100\%. We use frozen domain mappings, site families, and classification rules. Figure~14 shows three frequent categories with distinct editorial structures.

\begin{figure}[!htbp]\centering\renewcommand{\thefigure}{14}\includegraphics[width=\linewidth]{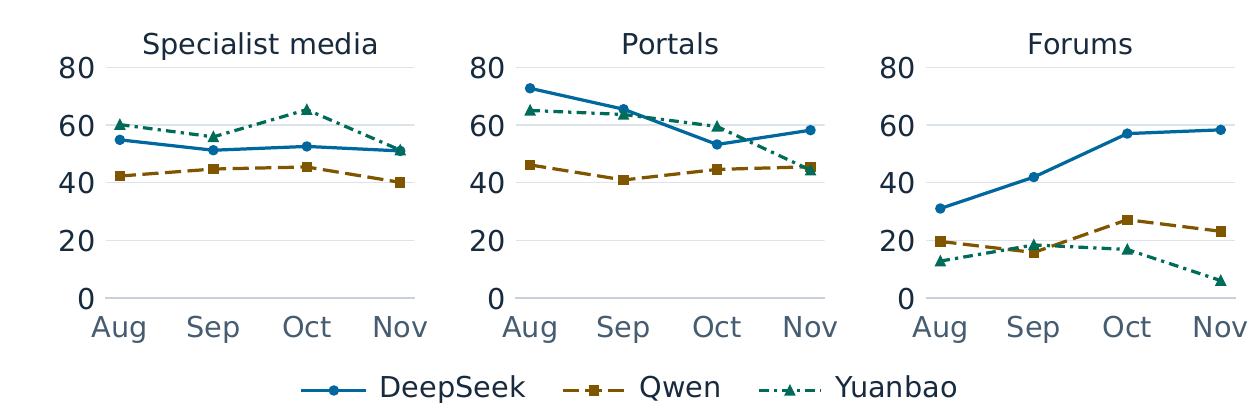}\caption{Percentage of eligible monthly responses containing at least one site of each type, pooling nine prompts. The first and last months are partial. September excludes 11 consecutive anomalous days.}\end{figure}

DeepSeek forum coverage rose from 31.1\% in August to 58.3\% in November, close to November portal coverage of 58.2\%.

On Yuanbao, commercial portal coverage fell from 63.6\% in September to 44.3\% in November, and community forum coverage fell from 18.4\% to 6.1\%. Citation counts per response also declined. Shorter lists offer fewer opportunities to observe any category.

Section~11.6 holds prompt and list length fixed. Coverage still declines for both categories, with a smaller decline for forums.

\Needspace{6\baselineskip}\phantomsection\addcontentsline{toc}{subsection}{8.4  Which findings depend on unclassified records?}
\subsection*{8.4\quad Which findings depend on unclassified records?}

In November, 37.8\%, 19.0\%, and 56.5\% of responses on the respective platforms included at least one unclassified domain. Known categories may be undercounted. URL-based recurrence includes unclassified pages.

\Needspace{6\baselineskip}\phantomsection\addcontentsline{toc}{subsection}{8.5  Many URLs appear on one day, a few account for most appearances}
\subsection*{8.5\quad Many URLs appear on one day, a few account for most appearances}

We count a URL as active on each distinct date when it appears for a given prompt. A page may have been published long before observation began. This measure describes only days seen in our lists. We count the same URL separately across prompts or platforms.

\begin{table}[!htbp]\centering
\renewcommand{\thetable}{21}
\caption{Active days and URL appearances}
\small
\begin{tabular}{@{}p{55.712pt}p{89.997pt}p{72.855pt}p{94.282pt}p{102.854pt}@{}}\toprule
\raggedright\bfseries Platform & \centering\bfseries Prompt–URL pairs & \centering\bfseries One day only & \centering\bfseries At least ten days & \centering\bfseries Share of appearances from $\geq$10 days \tabularnewline\midrule
\raggedright DeepSeek & \centering 11,772 & \centering 54.2\% & \centering 6.8\% & \centering 56.1\% \tabularnewline
\raggedright Qwen & \centering 8,267 & \centering 60.3\% & \centering 6.0\% & \centering 61.3\% \tabularnewline
\raggedright Yuanbao & \centering 22,242 & \centering 72.4\% & \centering 3.4\% & \centering 40.0\% \tabularnewline
\bottomrule\end{tabular}\end{table}

A URL seen eight times in a day counts once toward URL diversity but once per citing response toward appearances. The two denominators describe page variety and readers’ opportunities to encounter pages repeatedly.

\Needspace{6\baselineskip}\phantomsection\addcontentsline{toc}{subsection}{8.6  Are URLs absent yesterday new today?}
\subsection*{8.6\quad Are URLs absent yesterday new today?}

\begin{table}[!htbp]\centering
\renewcommand{\thetable}{22}
\caption{Daily continuation, return, and first observation}
\small
\begin{tabular}{@{}p{66.512pt}p{87.297pt}p{66.512pt}p{116.396pt}p{78.983pt}@{}}\toprule
\raggedright\bfseries Platform & \centering\bfseries Comparable URL-days & \centering\bfseries Also yesterday & \centering\bfseries Earlier but absent yesterday & \centering\bfseries First observed \tabularnewline\midrule
\raggedright DeepSeek & \centering 38,056 & \centering 16,696 & \centering 10,565 & \centering 10,795 \tabularnewline
\raggedright Qwen & \centering 25,146 & \centering 10,765 & \centering 6,503 & \centering 7,878 \tabularnewline
\raggedright Yuanbao & \centering 47,118 & \centering 12,164 & \centering 14,023 & \centering 20,931 \tabularnewline
\bottomrule\end{tabular}\end{table}

Within platform and prompt, 21,360 DeepSeek URL-days involved URLs absent yesterday. Of these, 10,565 had appeared earlier (49.5\%). Return shares for Qwen and Yuanbao were 45.2\% and 40.1\%.

We include a day in this comparison even if the previous day’s eligible responses contained no usable URLs. Longer histories offer more chances to recognize previously seen pages. Early gaps and the left boundary classify some older pages as first observations.

Using the first 14 days solely to build history gives return shares of 50.5\%, 46.8\%, and 41.5\%. Extending warm-up to 28 days gives 53.0\%, 49.8\%, and 43.1\%. Longer histories make returns easier to identify.

\Needspace{6\baselineskip}\phantomsection\addcontentsline{toc}{subsection}{8.7  How many baseline URLs return four weeks later?}
\subsection*{8.7\quad How many baseline URLs return four weeks later?}

Five baseline weeks yield 108 eligible platform–prompt–week combinations and 26,789 URL–baseline-week records grouped by active days. We check each follow-up week separately, allowing a URL to return after an absence.

\begin{figure}[!htbp]\centering\renewcommand{\thefigure}{15}\includegraphics[width=\linewidth]{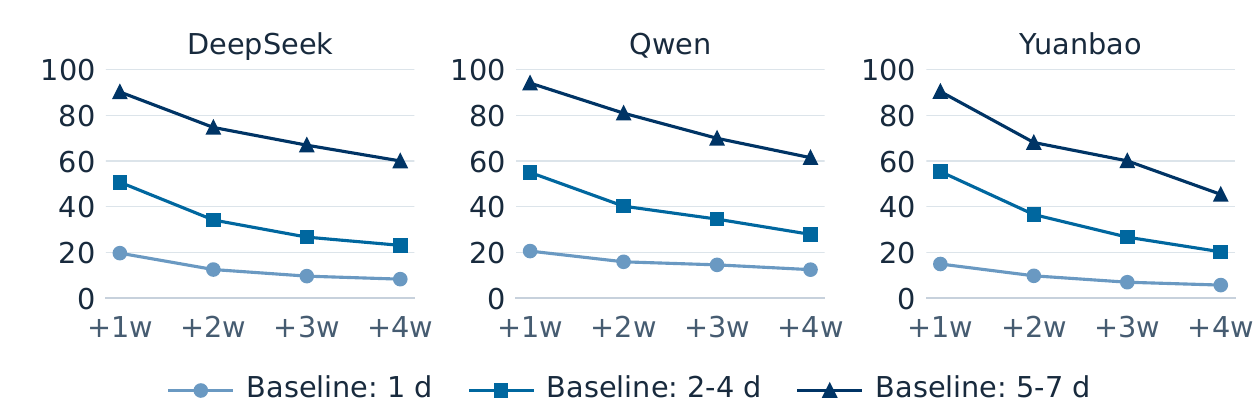}\caption{Percentage of baseline URLs seen in each subsequent week. Darker blue denotes more active days at baseline. Each group retains the same denominator throughout follow-up.}\end{figure}

\begin{table}[!htbp]\centering
\renewcommand{\thetable}{23}
\caption{Weekly recurrence by baseline activity}
\small
\begin{tabular}{@{}p{80.790pt}p{99.799pt}p{57.028pt}p{57.028pt}p{57.028pt}p{57.028pt}@{}}\toprule
\raggedright\bfseries Days present & \centering\bfseries URL–week records & \centering\bfseries Week +1 & \centering\bfseries Week +2 & \centering\bfseries Week +3 & \centering\bfseries Week +4 \tabularnewline\midrule
\raggedright 1 & \centering 18,037 & \centering 17.57\% & \centering 11.78\% & \centering 9.19\% & \centering 7.77\% \tabularnewline
\raggedright 2–4 & \centering 6,874 & \centering 53.20\% & \centering 36.30\% & \centering 28.40\% & \centering 23.19\% \tabularnewline
\raggedright 5–7 & \centering 1,878 & \centering 91.37\% & \centering 74.76\% & \centering 65.97\% & \centering 56.55\% \tabularnewline
\bottomrule\end{tabular}\end{table}

Fourth-week recurrence was 48.78 pp higher for URLs present on 5–7 baseline days than for those present on one. All 23 comparable platform–prompt combinations showed the same direction.

Baseline weeks are disjoint but follow-up windows overlap. Analyzed separately, the five high-activity cohorts had fourth-week recurrence of 52.58\%–61.03\%. Enrolling each URL only at its first eligible baseline within platform and prompt gave 51.75\% and 5.74\% for the high and low groups.

Appendix~D shuffles whole daily lists within nearby dates to examine how much of the gap accompanies pages’ own periods of activity.

\Needspace{6\baselineskip}\phantomsection\addcontentsline{toc}{subsection}{8.8  Do pages near the top return more often?}
\subsection*{8.8\quad Do pages near the top return more often?}

Counting active days takes a week. Position is visible immediately. We group the first three distinct URLs together and the fourth onward together. Starts must contain at least five distinct URLs and have eligible follow-ups at 3 hours and 1, 7, and 28 days. Empty follow-ups count as no recurrence.

\begin{figure}[!htbp]\centering\renewcommand{\thefigure}{16}\includegraphics[width=\linewidth]{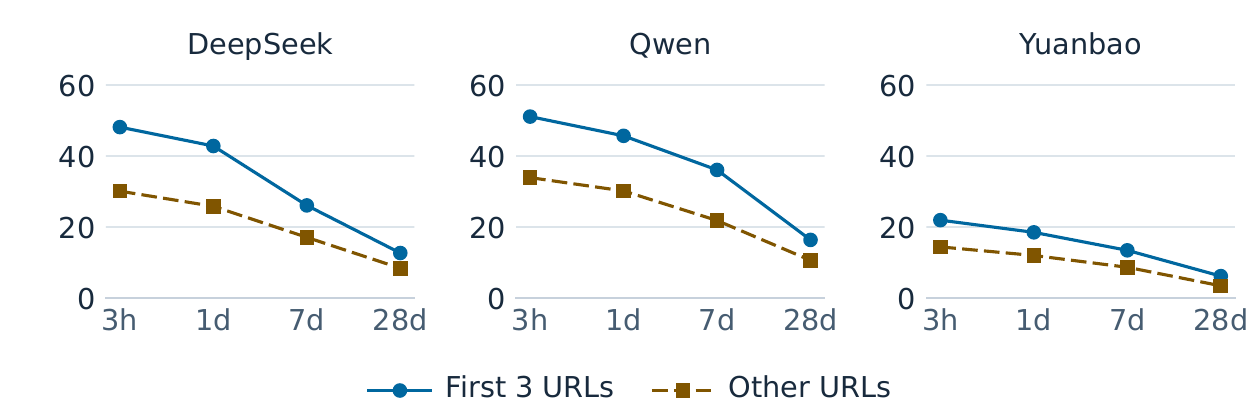}\caption{Percentage of initial URLs reappearing anywhere in the target list. We compute each group’s fraction per start, then weight starts equally.}\end{figure}

\begin{table}[!htbp]\centering
\renewcommand{\thetable}{24}
\caption{URL recurrence by initial position}
\small
\begin{tabular}{@{}p{55.712pt}p{51.427pt}p{102.854pt}p{102.854pt}p{102.854pt}@{}}\toprule
\raggedright\bfseries Platform & \centering\bfseries Starts & \centering\bfseries 3 h (first three / rest) & \centering\bfseries 1 week (first three / rest) & \centering\bfseries 4 weeks (first three / rest) \tabularnewline\midrule
\raggedright DeepSeek & \centering 1,956 & \centering 48.1\% / 30.1\% & \centering 26.1\% / 17.1\% & \centering 12.7\% / 8.4\% \tabularnewline
\raggedright Qwen & \centering 2,221 & \centering 51.1\% / 33.9\% & \centering 36.1\% / 21.9\% & \centering 16.4\% / 10.7\% \tabularnewline
\raggedright Yuanbao & \centering 1,700 & \centering 22.0\% / 14.4\% & \centering 13.5\% / 8.7\% & \centering 6.2\% / 3.5\% \tabularnewline
\bottomrule\end{tabular}\end{table}

At one week, the first three had higher recurrence in 23 of 24 comparable platform–prompt combinations. At four weeks this held in 22.

Position refers to the recorded list. Order may reflect citation order in the text, relevance, or product display rules. Page relevance could influence both position and recurrence.

\Needspace{10\baselineskip}\phantomsection\addcontentsline{toc}{section}{9  How citations and answers change together}
\section*{9\quad How citations and answers change together}

\Needspace{6\baselineskip}\phantomsection\addcontentsline{toc}{subsection}{9.1  At what level do sources change?}
\subsection*{9.1\quad At what level do sources change?}

At each lag we require normal parsing and eligible dates at both ends. Domains retain subdomains. For parseable URLs we standardize host case and slash conventions, remove fragments and utm\_ tracking parameters, retain other parameters, and do not follow redirects. We compare normalized URL sets per response. Reprints may have multiple URLs and dynamic pages may reuse old ones.

\begin{table}[!htbp]\centering
\renewcommand{\thetable}{25}
\caption{URL comparability. The final two columns require nonempty sets at both ends. The last counts pairs sharing no URL.}
\small
\begin{tabular}{@{}p{56.907pt}p{63.602pt}p{50.212pt}p{46.865pt}p{60.255pt}p{63.602pt}p{60.255pt}@{}}\toprule
\raggedright\bfseries Lag & \centering\bfseries Eligible pairs & \centering\bfseries Both empty & \centering\bfseries One empty & \centering\bfseries Neither empty & \centering\bfseries Identical sets & \centering\bfseries Disjoint sets \tabularnewline\midrule
\raggedright 1 d & \centering 19,019 & \centering 3,666 & \centering 446 & \centering 14,907 & \centering 28 & \centering 2,553 \tabularnewline
\raggedright 7 d & \centering 16,209 & \centering 3,091 & \centering 479 & \centering 12,639 & \centering 5 & \centering 3,298 \tabularnewline
\raggedright 28 d & \centering 11,797 & \centering 2,167 & \centering 466 & \centering 9,164 & \centering 0 & \centering 4,121 \tabularnewline
\bottomrule\end{tabular}\end{table}

At four weeks, none of 9,164 nonempty pairs had identical sets and 4,121 shared no URL. Table~6 separates domain and page retention at common starts.

\Needspace{6\baselineskip}\phantomsection\addcontentsline{toc}{subsection}{9.2  Do similar sources accompany similar answers?}
\subsection*{9.2\quad Do similar sources accompany similar answers?}

\begin{figure}[!htbp]\centering\renewcommand{\thefigure}{17}\includegraphics[width=\linewidth]{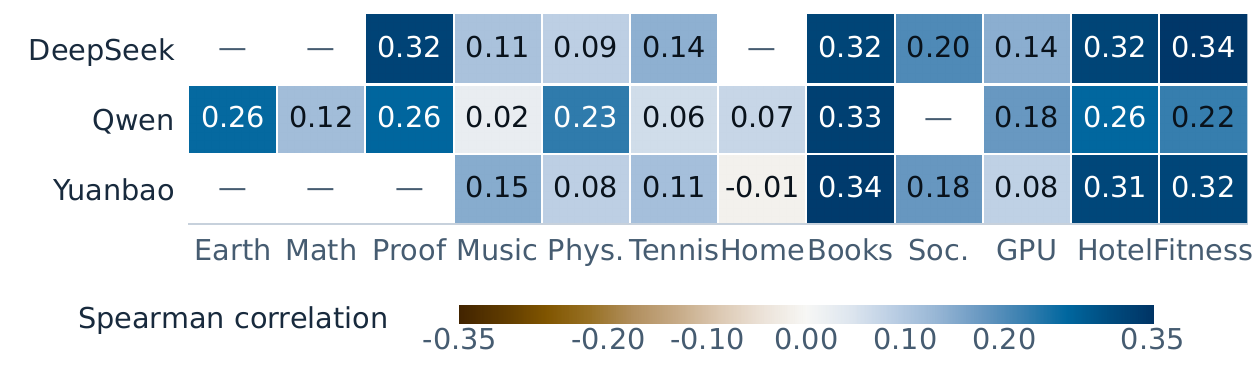}\caption{Spearman correlations between URL and text overlap at one week. Brown indicates negative and blue positive correlations. Intensity gives distance from zero. Dashes indicate fewer than 30 pairs.}\end{figure}

Across 12 prompts, 29 platform–prompt combinations qualified. Of these, 28 coefficients were positive and the median was 0.177. Removing four L0 combinations leaves 25 across the nine web-oriented prompts, with median 0.176. The only negative value was near zero for Yuanbao household recommendations (47 pairs, $-$0.012).

\Needspace{6\baselineskip}\phantomsection\addcontentsline{toc}{subsection}{9.3  Do shared pages correspond to shared names or shared wording?}
\subsection*{9.3\quad Do shared pages correspond to shared names or shared wording?}

We compare responses one week apart, requiring usable URLs and identifiable entities in both responses. The last two columns separate pairs by whether they share any URL and give counts retaining the same person or concept as list leader over group totals.

\begin{table}[!htbp]\centering
\renewcommand{\thetable}{26}
\caption{Rank correlations of URL overlap with entity and text overlap}
\small
\begin{tabular}{@{}p{64.272pt}p{48.204pt}p{32.136pt}p{56.238pt}p{48.204pt}p{76.323pt}p{76.323pt}@{}}\toprule
\raggedright\bfseries Platform & \centering\bfseries Prompt & \centering\bfseries Pairs & \centering\bfseries URL–entity & \centering\bfseries URL–text & \centering\bfseries Same leader, disjoint & \centering\bfseries Same leader, shared \tabularnewline\midrule
\raggedright DeepSeek & \centering Singers & \centering 501 & \centering 0.152 & \centering 0.108 & \centering 1/11 & \centering 283/490 \tabularnewline
\raggedright DeepSeek & \centering Physics & \centering 500 & \centering 0.056 & \centering 0.085 & \centering 22/39 & \centering 298/461 \tabularnewline
\raggedright DeepSeek & \centering Tennis & \centering 501 & \centering 0.126 & \centering 0.140 & \centering 117/172 & \centering 217/329 \tabularnewline
\raggedright Qwen & \centering Singers & \centering 536 & \centering 0.203 & \centering 0.024 & \centering 20/67 & \centering 160/469 \tabularnewline
\raggedright Qwen & \centering Physics & \centering 476 & \centering 0.154 & \centering 0.226 & \centering 41/58 & \centering 201/418 \tabularnewline
\raggedright Qwen & \centering Tennis & \centering 537 & \centering 0.264 & \centering 0.061 & \centering 20/43 & \centering 321/494 \tabularnewline
\raggedright Yuanbao & \centering Singers & \centering 487 & \centering 0.156 & \centering 0.146 & \centering 15/38 & \centering 157/449 \tabularnewline
\raggedright Yuanbao & \centering Physics & \centering 50 & \centering $-$0.227 & \centering 0.084 & \centering 8/13 & \centering 30/37 \tabularnewline
\raggedright Yuanbao & \centering Tennis & \centering 486 & \centering 0.039 & \centering 0.114 & \centering 106/187 & \centering 246/299 \tabularnewline
\bottomrule\end{tabular}\end{table}

For Qwen’s responses to the singers prompt, URL overlap correlated 0.203 with entity overlap and only 0.024 with text overlap. Responses with similar pages may list similar people while rewriting their profiles.

For DeepSeek’s responses to the tennis prompt, the same leader appeared in 68.0\% of pairs without shared URLs and 66.0\% with shared URLs, a difference of about two percentage points. Yuanbao rates were 56.7\% and 82.3\%. Even within one prompt, the relationship between shared pages and leader retention varies by platform.

\Needspace{6\baselineskip}\phantomsection\addcontentsline{toc}{subsection}{9.4  When do measures move in opposite directions?}
\subsection*{9.4\quad When do measures move in opposite directions?}

For 5,370 eligible starts we select the starting response and follow-ups three hours and four weeks later. We compare both follow-ups with the same start and classify changes in overlap as decreases, ties, or increases. For comparability with other lags, URLs and bold spans must also be available at one day and one week.

\begin{table}[!htbp]\centering
\renewcommand{\thetable}{27}
\caption{Joint counts of changes in URL and text overlap}
\small
\begin{tabular}{@{}p{131.274pt}p{76.576pt}p{76.576pt}p{65.637pt}p{65.637pt}@{}}\toprule
\raggedright\bfseries Four weeks vs. three hours & \centering\bfseries Text down & \centering\bfseries Text tied & \centering\bfseries Text up & \centering\bfseries Total \tabularnewline\midrule
\raggedright URLs down & \centering 2,522 & \centering 806 & \centering 929 & \centering 4,257 \tabularnewline
\raggedright URLs tied & \centering 224 & \centering 228 & \centering 109 & \centering 561 \tabularnewline
\raggedright URLs up & \centering 222 & \centering 154 & \centering 176 & \centering 552 \tabularnewline
\raggedright Total & \centering 2,968 & \centering 1,188 & \centering 1,214 & \centering 5,370 \tabularnewline
\bottomrule\end{tabular}\end{table}

For 4,257 starting responses, URL overlap was lower at four weeks than at three hours. Among them, 929 showed increased text overlap. Including 222 with higher URL overlap and lower text overlap gives 1,151 starts (21.4\%) with strictly opposite movements.

\Needspace{6\baselineskip}\phantomsection\addcontentsline{toc}{subsection}{9.5  A floor at zero}
\subsection*{9.5\quad A floor at zero}

After just three hours, 1,654 starts shared no 12-character string with the follow-up. Further rewriting at four weeks cannot lower this measure. Among starts with declining URL overlap, 1,119 were already at this floor.

Thus the 806 cases of lower URL overlap and unchanged text overlap in Table~27 include pairs of zeros. Zero means only that no identical contiguous string was long enough.

One key article may occupy a single slot in the citation list. To check which names and profile details recur, we return to the article itself. Section~10 shifts from comparing URL sets to reconstructing a ranking.

\Needspace{10\baselineskip}\phantomsection\addcontentsline{toc}{section}{10  When the same article reappears}
\section*{10\quad When the same article reappears}

\Needspace{6\baselineskip}\phantomsection\addcontentsline{toc}{subsection}{10.1  Two reference versions of a singers ranking}
\subsection*{10.1\quad Two reference versions of a singers ranking}

Sohu and Toutiao carried versions of a retrospective on the top ten Chinese-language singers of 2000 \cite{ref7,ref8}. The Qwen record at 19:00 on 17 August 2026 preserved excerpts of 1,118 and 1,070 characters. Both count down from tenth to first. Restoring numerical order gives Fish Leong, Terry Lin, Sandy Lam, Yuki Hsu, René Liu, Nicholas Tse, Karen Mok, Elva Hsiao, Where Chou, and Kelly Chen. We use this sequence as a textual reference without judging its historical merits.

Of 2,267 singers responses, we sequentially excluded 69 on parsing fault dates, 261 during the erroneous capture period, 10 partial parses, and 2 normally parsed empty URL lists, leaving 1,925. We identified 1,124 complete rankings, of which 960 cited at least one reference version.

After removing links and formatting we require one consecutive sequence from 1 to 10 or 10 to 1, restoring countdowns by rank. We exclude lists that continue directly to rank 11, repeat a name, or show clear evidence of a tie. Exact order requires agreement at all ten positions. Starting at rank ten in each excerpt, we remove links, punctuation, spaces, and formatting, then take contiguous 12-character strings common to both versions. We search each numbered answer entry separately. Any single hit qualifies, with no concatenation across entries. This detects small amounts of reuse, unlike the whole-answer set overlap in Section~4.

\begin{table}[!htbp]\centering
\renewcommand{\thetable}{28}
\caption{Two tests per citing list. Order only excludes wording matches. Wording only includes changes to membership or rank.}
\small
\begin{tabular}{@{}p{81.740pt}p{57.699pt}p{57.699pt}p{72.124pt}p{81.740pt}p{57.699pt}@{}}\toprule
\raggedright\bfseries Platform & \centering\bfseries Lists & \centering\bfseries Both & \centering\bfseries Order only & \centering\bfseries Wording only & \centering\bfseries Neither \tabularnewline\midrule
\raggedright DeepSeek & \centering 356 & \centering 28 & \centering 316 & \centering 1 & \centering 11 \tabularnewline
\raggedright Qwen & \centering 346 & \centering 58 & \centering 74 & \centering 122 & \centering 92 \tabularnewline
\raggedright Yuanbao & \centering 258 & \centering 0 & \centering 0 & \centering 28 & \centering 230 \tabularnewline
\bottomrule\end{tabular}\end{table}

DeepSeek matched reference order on 344/356 lists and wording on 29. Qwen matched on 132/346 and 180/346, respectively, and Yuanbao on 0/258 and 28/258. Qwen retained recognizable phrases in 122 lists that differed in order.

At 19:00 on 22 November, Qwen put Richie Jen first and moved Sandy Lam from third to eighth. The account of her song “\zh{至\allowbreak{}少\allowbreak{}还\allowbreak{}有\allowbreak{}你}” still said that she initially found it “\zh{太\allowbreak{}土}” (too corny). The anecdote appears in both texts. Its factual accuracy lies outside this comparison.

\Needspace{6\baselineskip}\phantomsection\addcontentsline{toc}{subsection}{10.2  People, positions, songs, and sentences}
\subsection*{10.2\quad People, positions, songs, and sentences}

The article assigns one singer to each position and one song to each singer. Aligning entries distinguishes who appears from what is said about them. Moving the same singer–song pair from first to fifth preserves membership and song correspondence but loses the position match.

For example, Fish Leong’s presence adds one membership match. First place adds a position match. We then search her own entry for the contiguous characters “\zh{勇\allowbreak{}气}” (Courage). A hit adds one song match. Occurrences under other singers do not count. Short titles can also be ordinary words, making the pattern across all ten pairs more informative.

\begin{table}[!htbp]\centering
\renewcommand{\thetable}{29}
\caption{Means per list for the 960 complete rankings citing the retrospective, by platform and order agreement}
\small
\begin{tabular}{@{}p{64.934pt}p{61.114pt}p{45.836pt}p{72.573pt}p{72.573pt}p{91.671pt}@{}}\toprule
\raggedright\bfseries Platform & \centering\bfseries Exact order & \centering\bfseries Lists & \centering\bfseries Shared singers & \centering\bfseries Same positions & \centering\bfseries Singer–song matches \tabularnewline\midrule
\raggedright DeepSeek & \centering No & \centering 12 & \centering 2.67 & \centering 0.50 & \centering 2.08 \tabularnewline
\raggedright DeepSeek & \centering Yes & \centering 344 & \centering 10.00 & \centering 10.00 & \centering 9.86 \tabularnewline
\raggedright Qwen & \centering No & \centering 214 & \centering 6.08 & \centering 1.29 & \centering 6.01 \tabularnewline
\raggedright Qwen & \centering Yes & \centering 132 & \centering 10.00 & \centering 10.00 & \centering 10.00 \tabularnewline
\raggedright Yuanbao & \centering No & \centering 258 & \centering 2.47 & \centering 0.26 & \centering 2.15 \tabularnewline
\bottomrule\end{tabular}\end{table}

Qwen retained all ten singer–song pairs in 141 lists. Of these, 132 matched the reference order exactly and 9 changed positions. A test of exact order alone would classify those 9 lists in the same way as lists that replaced most of the singers.

DeepSeek retained all ten pairs in 332 lists. Raising the wording threshold from 12 to 18 characters reduced DeepSeek matches from 29 to zero. Qwen still had 107 and Yuanbao 9.

Do singers and songs still appear together without the retrospective in the citations? Counting each shared singer once per list, Qwen included the corresponding song in 2,607/2,622 instances (99.4\%) with the article and 192/199 (96.5\%, 44 lists) without it. Yuanbao figures were 554/638 (86.8\%) and 287/319 (90.0\%, 119 lists). Only one DeepSeek list omitted the article.

Singer–song associations were common in both groups. They show what survives reordering but offer little evidence on their own about which article supplied the information.

\Needspace{6\baselineskip}\phantomsection\addcontentsline{toc}{subsection}{10.3  The order persists as profiles shrink}
\subsection*{10.3\quad The order persists as profiles shrink}

\begin{figure}[!htbp]\centering\renewcommand{\thefigure}{18}\includegraphics[width=\linewidth]{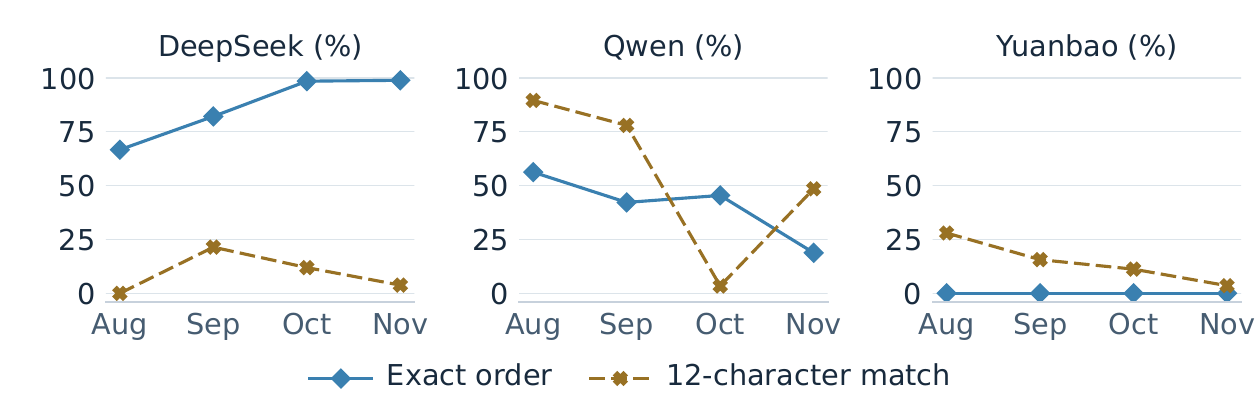}\caption{Monthly rates for single complete numbered top tens citing either version. August through November denominators were 9, 28, 134, 185 for DeepSeek, 48, 109, 88, 101 for Qwen, and 25, 32, 116, 85 for Yuanbao. The first and last months are partial.}\end{figure}

Qwen reproduced the reference order in 46 of 109 lists in September and 40 of 88 in October. Wording matches fell from 85/109 to 3/88. In November they recovered to 49/101 while order matches fell to 19/101. Mean combined lengths of the ten entries were 549, 224, and 439 characters across these months.

\Needspace{6\baselineskip}\phantomsection\addcontentsline{toc}{subsection}{10.4  Dates, format, and opportunities to match}
\subsection*{10.4\quad Dates, format, and opportunities to match}

Among prose lists alone, Qwen matched wording in 84/88, 3/23, and 49/64 cases in September, October, and November. The shift persists within format. Weighting equally the 64 days with comparable lists on all platforms gives order match rates of 90.6\%, 32.6\%, and 0\%, and wording rates of 12.8\%, 34.3\%, and 8.4\%.

DeepSeek and Qwen both qualified at 153 paired time slots across 66 days. We first gave each slot equal weight. DeepSeek matched the reference order in 142 lists and Qwen in 46. The corresponding counts for wording matches were 13 and 69. The difference in order match rates (DeepSeek minus Qwen) was +62.75 pp, with a seven-day block interval of [40.91, 74.45]. For wording, the difference was $-$36.60 pp, with an interval of [$-$58.28, $-$4.43]. With 28-day blocks, the wording interval was [$-$53.09, 3.68].

This calculation gives more weight to dates with more paired observations. We therefore repeated the comparison on the same sample, averaging the paired differences within each day and then giving each of the 66 days equal weight. The differences were +54.20 pp for order and $-$26.99 pp for wording. Both gaps narrowed without changing direction. Requiring identical combinations of article versions and display formats leaves only 5 pairs.

\Needspace{6\baselineskip}\phantomsection\addcontentsline{toc}{subsection}{10.5  Asking again three hours later}
\subsection*{10.5\quad Asking again three hours later}

When both responses cited the retrospective, 262/268, 38/212, and 1/114 pairs on the respective platforms retained identical order. We next compare the same weekday and hour a week apart.

\Needspace{6\baselineskip}\phantomsection\addcontentsline{toc}{subsection}{10.6  If both answers cite the retrospective, do their rankings agree?}
\subsection*{10.6\quad If both answers cite the retrospective, do their rankings agree?}

We now compare two answers directly, a week apart. Both must come from the same platform and hour, cite at least one reference version, and contain exactly one identifiable complete numbered list. Two lists may both depart from the article and still agree if all ten singers and positions match one another.

\begin{table}[!htbp]\centering
\renewcommand{\thetable}{30}
\caption{Weekly pairs citing the retrospective at both ends}
\small
\begin{tabular}{@{}p{64.332pt}p{45.411pt}p{56.764pt}p{60.548pt}p{90.822pt}p{90.822pt}@{}}\toprule
\raggedright\bfseries Platform & \centering\bfseries Pairs & \centering\bfseries Same No. 1 & \centering\bfseries Exact order & \centering\bfseries Wording status switched & \centering\bfseries Exact order and switch \tabularnewline\midrule
\raggedright DeepSeek & \centering 210 & \centering 207 & \centering 205 & \centering 20 & \centering 20 \tabularnewline
\raggedright Qwen & \centering 148 & \centering 64 & \centering 26 & \centering 42 & \centering 10 \tabularnewline
\raggedright Yuanbao & \centering 82 & \centering 26 & \centering 0 & \centering 19 & \centering 0 \tabularnewline
\bottomrule\end{tabular}\end{table}

In 20 DeepSeek pairs, only one of the two responses matched the reference wording. All 20 pairs retained exactly the same ordering of the ten singers. Of 42 Qwen switches, 10 retained exact order. Yuanbao had 26 pairs with the same No. 1 but none matching all ten positions.

DeepSeek agreed in exact order in 205/210 pairs (97.62\%). Independent draws from the observed order frequencies at each end predict 97.64\% agreement (Appendix~C). One ordering dominated the sample. Its frequency largely explains why the same ten singers appeared in the same order a week later.

\Needspace{6\baselineskip}\phantomsection\addcontentsline{toc}{subsection}{10.7  Matching reference versions and formats}
\subsection*{10.7\quad Matching reference versions and formats}

Requiring identical combinations of cited versions and matching formats (both prose lists or both tables) leaves 194 DeepSeek pairs. Of these, 190 agreed in order and 17 retained order while switching wording status. Of 55 remaining Qwen pairs, 13 agreed in order, 4 switched wording status, and 2 did both.

Qwen’s switch rate fell from 42/148 to 4/55. This restriction removes nearly two thirds of pairs, changing sample composition alongside format.

\Needspace{6\baselineskip}\phantomsection\addcontentsline{toc}{subsubsection}{10.7.1  The nine positions after No. 1}
\subsubsection*{10.7.1\quad The nine positions after No. 1}

All 82 Yuanbao pairs differed in order. How many singers did they still share in the top three? At each depth k, we treat the first k names on each list as a set and divide the intersection size by k to obtain A(k).

\begin{figure}[!htbp]\centering\renewcommand{\thefigure}{19}\includegraphics[width=\linewidth]{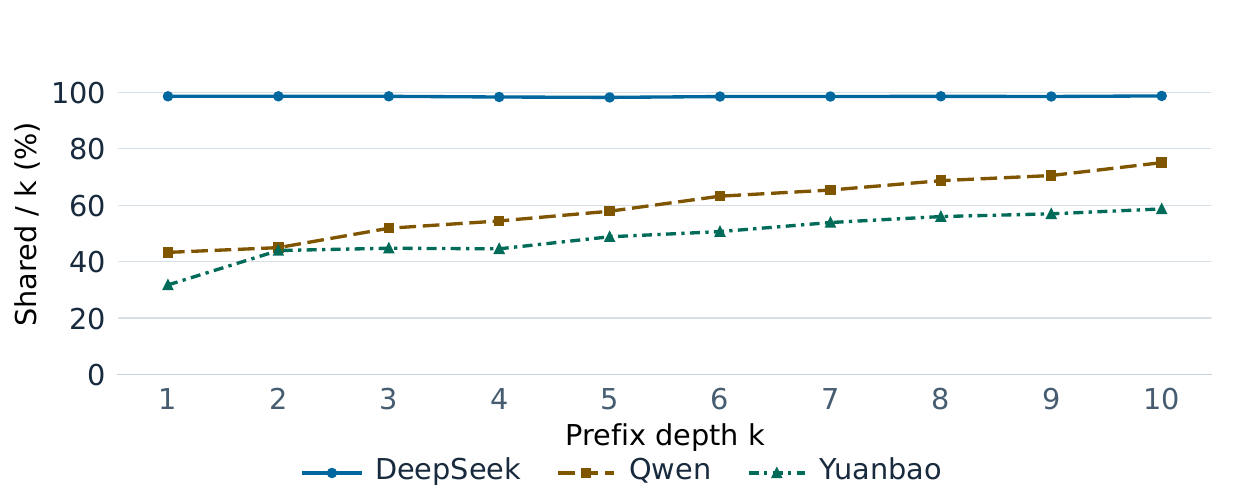}\caption{Weekly pairs from Table~30. We divide the shared count by k at each depth and average equally over pairs. The horizontal axis shows reading depth. The denominator differs from Jaccard’s.}\end{figure}

\begin{table}[!htbp]\centering
\renewcommand{\thetable}{31}
\caption{Prefix overlap and extrapolated RBO at three depth weights}
\small
\begin{tabular}{@{}p{76.729pt}p{54.162pt}p{54.162pt}p{54.162pt}p{54.162pt}p{54.162pt}p{54.162pt}@{}}\toprule
\raggedright\bfseries Platform & \centering\bfseries A(3) & \centering\bfseries A(5) & \centering\bfseries A(10) & \centering\bfseries p=0.80 & \centering\bfseries p=0.90 & \centering\bfseries p=0.95 \tabularnewline\midrule
\raggedright DeepSeek & \centering 0.986 & \centering 0.982 & \centering 0.987 & \centering 0.985 & \centering 0.986 & \centering 0.986 \tabularnewline
\raggedright Qwen & \centering 0.518 & \centering 0.578 & \centering 0.751 & \centering 0.557 & \centering 0.629 & \centering 0.682 \tabularnewline
\raggedright Yuanbao & \centering 0.447 & \centering 0.488 & \centering 0.587 & \centering 0.459 & \centering 0.509 & \centering 0.543 \tabularnewline
\bottomrule\end{tabular}\end{table}

Following Webber et al. \cite{ref27} for equal-length lists, \[\mathrm{RBO}=(1-p)\sum_{k=1}^{10}p^{k-1}A(k)+p^{10}A(10),\] summed over k from 1 to 10. The tail extrapolates the last prefix agreement. Smaller p gives earlier positions greater weight. The three values assess sensitivity to weighting and were not estimated from clicks.

Yuanbao still shared 5.87 singers per pair on average. Prefix overlap retains information lost when exact agreement reaches zero.

\Needspace{6\baselineskip}\phantomsection\addcontentsline{toc}{subsubsection}{10.7.2  A weekly pattern or a feature of the period?}
\subsubsection*{10.7.2\quad A weekly pattern or a feature of the period?}

Of 148 Qwen pairs, 42 switched from a wording match to a miss or vice versa. If we draw the two responses independently using the full-period match frequencies at each end, we expect the match status to change in nearly half of the pairs. October’s low match rate suggests a closer baseline.

We keep the start and replace only the endpoint. Candidates come from weekly endpoints on the same platform and must still cite the retrospective and contain a complete numbered ranking. We restrict candidates in turn to the same calendar month, within seven days, within three days, and other hours on the same day. Local schemes exclude both original responses. We weight eligible endpoints equally for each start, then weight comparable starts equally.

\begin{figure}[!htbp]\centering\renewcommand{\thefigure}{20}\includegraphics[width=\linewidth]{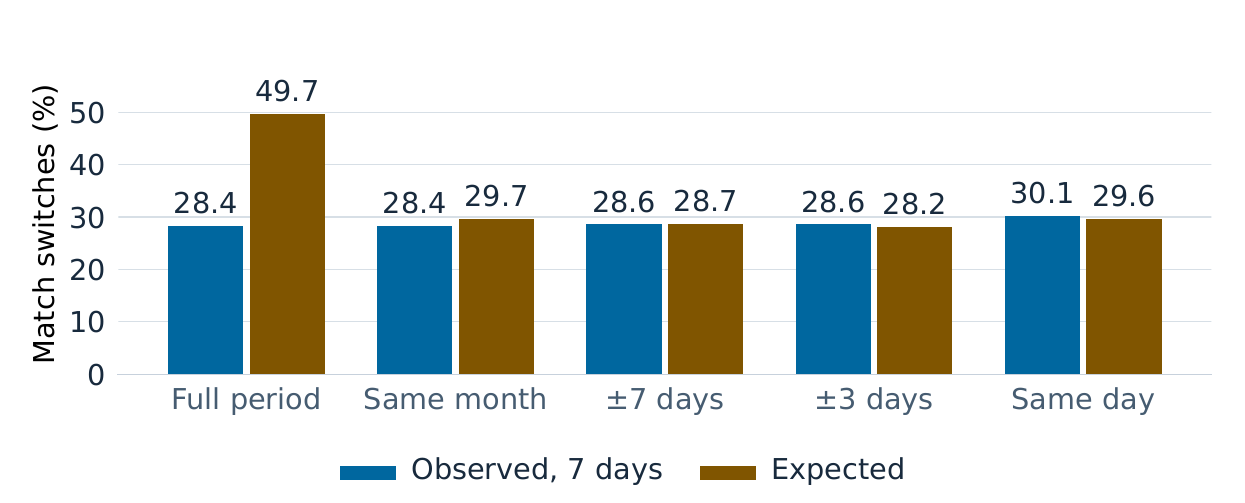}\caption{A Qwen match requires at least one contiguous 12-character string in a numbered entry shared with both reference excerpts. Two matches can involve different sentences. Each comparison uses its own eligible sample.}\end{figure}

\begin{table}[!htbp]\centering
\renewcommand{\thetable}{32}
\caption{Endpoint windows and differences from observed rates}
\small
\begin{tabular}{@{}p{107.637pt}p{70.521pt}p{81.655pt}p{81.655pt}p{74.232pt}@{}}\toprule
\raggedright\bfseries Endpoint pool & \centering\bfseries Eligible pairs & \centering\bfseries Observed switches & \centering\bfseries Expected switches & \centering\bfseries Difference (pp) \tabularnewline\midrule
\raggedright Full period & \centering 148 & \centering 28.38\% & \centering 49.68\% & \centering $-$21.30 \tabularnewline
\raggedright Same month & \centering 148 & \centering 28.38\% & \centering 29.69\% & \centering $-$1.31 \tabularnewline
\raggedright ±7 days & \centering 147 & \centering 28.57\% & \centering 28.72\% & \centering $-$0.15 \tabularnewline
\raggedright ±3 days & \centering 147 & \centering 28.57\% & \centering 28.18\% & \centering 0.39 \tabularnewline
\raggedright Other hours that day & \centering 136 & \centering 30.15\% & \centering 29.57\% & \centering 0.58 \tabularnewline
\bottomrule\end{tabular}\end{table}

Within seven days, one pair lacked an alternative endpoint. Among the remaining 147, observed and expected switch rates were 28.57\% and 28.72\%, a difference of just $-$0.15 pp.

The full-period baseline often pairs long September profiles with short October tables. Preserving the local distribution of wording matches leaves little excess stability in the actual weekly pairs.

\Needspace{6\baselineskip}\phantomsection\addcontentsline{toc}{subsection}{10.8  A specific term in physics}
\subsection*{10.8\quad A specific term in physics}

The prompt asks for three major unsolved problems in modern physics. A frequently cited Zhihu answer \cite{ref9} discusses quantum gravity, then high-temperature superconductivity, then dark matter and dark energy together. Counting terms could easily split the last two. We therefore check only for “\zh{高\allowbreak{}温\allowbreak{}超\allowbreak{}导}” (high-temperature superconductivity), leaving grouping aside.

\begin{table}[!htbp]\centering
\renewcommand{\thetable}{33}
\caption{Both prompts exclude anomalous dates and require a usable URL. Outcomes differ, so percentages are comparable within rows only.}
\small
\begin{tabular}{@{}p{101.448pt}p{185.988pt}p{76.086pt}p{59.178pt}@{}}\toprule
\raggedright\bfseries Platform and prompt & \raggedright\bfseries Outcome & \raggedright\bfseries Focal source listed & \raggedright\bfseries Absent \tabularnewline\midrule
\raggedright DeepSeek, physics & \raggedright High-temperature superconductivity mentioned & \raggedright 180/281 & \raggedright 1/361 \tabularnewline
\raggedright Qwen, tennis (Nov) & \raggedright Three full names in order & \raggedright 160/188 & \raggedright 18/22 \tabularnewline
\bottomrule\end{tabular}\end{table}

Among 642 eligible DeepSeek responses, 64.1\% mentioned the term when the page was listed and 0.3\% when absent. On 61 of 75 days containing both conditions, the mention rate was higher when the page appeared.

This comparison requires only that both conditions occur on the same day. When the page appears in the citation list, other retrieved pages may also discuss high-temperature superconductivity. The model may also have selected that topic independently of this particular page.

\Needspace{6\baselineskip}\phantomsection\addcontentsline{toc}{subsection}{10.9  Old and new tennis rankings}
\subsection*{10.9\quad Old and new tennis rankings}

The older headline fragment “\zh{辛\allowbreak{}纳\allowbreak{}稳\allowbreak{}居\allowbreak{}第}1\zh{，\allowbreak{}阿\allowbreak{}卡\allowbreak{}第}2” (Sinner holds first, Alcaraz second) corresponds to Sinner, Alcaraz, Zverev. The newer “\zh{兹\allowbreak{}维\allowbreak{}列\allowbreak{}夫\allowbreak{}登\allowbreak{}顶\allowbreak{}世\allowbreak{}界\allowbreak{}第\allowbreak{}一！\allowbreak{}辛\allowbreak{}纳\allowbreak{}第\allowbreak{}二}” (Zverev becomes world No. 1, Sinner second) gives Zverev, Sinner, Alcaraz. We group reprints by headline and check the first occurrence of each full Chinese name. Missing names, abbreviations alone, and other orders count as mismatches. Asked for the strongest active players, an answer may discuss achievements before ranking points.

In November, 160/188 Qwen responses listing the new headline matched the new order, as did 18/22 without it. By list order, counts were 163/188 and 17/22. Of 54 responses listing both headlines, 52 matched the new order. The comparison group without the new headline is small.

These cases illustrate the value of contemporaneous comparisons. Physics retains a strong within-day association with a term. In tennis, the season’s progress or simultaneous updates across sources could also explain the order.

\Needspace{10\baselineskip}\phantomsection\addcontentsline{toc}{section}{11  Robustness and variation across prompts}
\section*{11\quad Robustness and variation across prompts}

\Needspace{6\baselineskip}\phantomsection\addcontentsline{toc}{subsection}{11.1  What survives alternative comparisons?}
\subsection*{11.1\quad What survives alternative comparisons?}

\begin{table}[!htbp]\centering
\renewcommand{\thetable}{34}
\caption{Increase in length gap from one to four weeks. The first three rows share starts across platforms. The last uses all available records at each lag.}
\small
\begin{tabular}{@{}p{141.338pt}p{70.669pt}p{70.669pt}p{62.355pt}p{70.669pt}@{}}\toprule
\raggedright\bfseries Condition & \centering\bfseries Starts & \centering\bfseries DeepSeek & \centering\bfseries Qwen & \centering\bfseries Yuanbao \tabularnewline\midrule
\raggedright Common starts & \centering 3,572 & \centering 0.025 & \centering 0.062 & \centering 0.038 \tabularnewline
\raggedright At least 150 characters & \centering 3,566 & \centering 0.025 & \centering 0.057 & \centering 0.039 \tabularnewline
\raggedright No weekly endpoint reuse & \centering 726 & \centering 0.056 & \centering 0.082 & \centering 0.046 \tabularnewline
\raggedright All available & \centering Varies by lag & \centering 0.029 & \centering 0.050 & \centering 0.042 \tabularnewline
\bottomrule\end{tabular}\end{table}

Row three retains the first seven days of each 35-day cycle as starts. The increase rises from 0.025 to 0.056 for DeepSeek and from 0.062 to 0.082 for Qwen. This choice also changes calendar coverage. Appendix~E shifts the starting offset one day at a time.

\Needspace{6\baselineskip}\phantomsection\addcontentsline{toc}{subsection}{11.2  Individual prompts and groups}
\subsection*{11.2\quad Individual prompts and groups}

\begin{table}[!htbp]\centering
\renewcommand{\thetable}{35}
\caption{Original groups of three prompts, weighting platforms equally. Overlap is Jaccard similarity of 12-character sets in percent.}
\small
\begin{tabular}{@{}p{65.637pt}p{98.455pt}p{98.455pt}p{76.576pt}p{76.576pt}@{}}\toprule
\raggedright\bfseries Group & \centering\bfseries Overlap, 1 wk & \centering\bfseries Overlap, 4 wk & \centering\bfseries Gap, 1 wk & \centering\bfseries Gap, 4 wk \tabularnewline\midrule
\raggedright L0 & \centering 1.39\% & \centering 0.85\% & \centering 0.248 & \centering 0.292 \tabularnewline
\raggedright L1 & \centering 0.95\% & \centering 0.54\% & \centering 0.252 & \centering 0.276 \tabularnewline
\raggedright L2 & \centering 0.46\% & \centering 0.17\% & \centering 0.264 & \centering 0.325 \tabularnewline
\raggedright L3 & \centering 1.15\% & \centering 1.00\% & \centering 0.258 & \centering 0.295 \tabularnewline
\bottomrule\end{tabular}\end{table}

Open recommendations (L2) already showed little literal repetition at one week, reaching just 0.17\% overlap at four weeks. L3 showed a smaller decline. Each group has only three fixed prompts. Appendix~B gives prompt-level contrasts.

\Needspace{6\baselineskip}\phantomsection\addcontentsline{toc}{subsection}{11.3  Pairs crossing the citation format change}
\subsection*{11.3\quad Pairs crossing the citation format change}

For DeepSeek alone we retain starts with both one- and four-week endpoints, splitting them by whether the four-week endpoint falls on or after 13 November. In the crossing group the latest one-week endpoint is 6 November, so the one-week comparison remains entirely before the boundary. Both lags share the starting response. Unlike Section~5.4, this sample requires no other platform. Within each group, Table~36 averages slots within prompt and start date, dates within prompt, then prompts equally.

\begin{table}[!htbp]\centering
\renewcommand{\thetable}{36}
\caption{Common starts by timing of the four-week endpoint}
\small
\begin{tabular}{@{}p{83.598pt}p{55.732pt}p{65.020pt}p{65.020pt}p{69.665pt}p{69.665pt}@{}}\toprule
\raggedright\bfseries Four-week end & \centering\bfseries Starts & \centering\bfseries Gap, 1 wk & \centering\bfseries Gap, 4 wk & \centering\bfseries Text, 1 wk & \centering\bfseries Text, 4 wk \tabularnewline\midrule
\raggedright Before & \centering 4,575 & \centering 0.229 & \centering 0.259 & \centering 1.08\% & \centering 0.81\% \tabularnewline
\raggedright Crosses & \centering 1,196 & \centering 0.213 & \centering 0.214 & \centering 1.34\% & \centering 1.10\% \tabularnewline
\bottomrule\end{tabular}\end{table}

For 1,196 starts crossing 13 November, the gap with links retained rose from 0.260 to 0.451. After normalization it barely moved, from 0.213 to 0.214. Text overlap fell by 0.27 and 0.24 pp in the two groups. The format shift affected raw length far more than wording overlap.

Of 1,511 DeepSeek starts in Figure~2, only the 70-day endpoint crossed this date for 760, both distant endpoints crossed for 83, and neither crossed for 668.

\Needspace{6\baselineskip}\phantomsection\addcontentsline{toc}{subsection}{11.4  Sensitivity of the citation association}
\subsection*{11.4\quad Sensitivity of the citation association}

Raising the minimum number of weekly pairs from 30 to 50 leaves 28 combinations. Raising it to 100 leaves 26. Both yield median correlations of 0.188 with all coefficients positive. Including partial parses or requiring at least 150 characters yields a median of 0.177 at the original threshold.

More URLs or longer answers can change opportunities for overlap. Within each stratum we assign average ranks to each overlap measure, shorter and longer answer lengths, lower and higher net citation counts, and start date. We regress each overlap rank on the five remaining controls and an intercept, then compute Pearson correlation between residuals. The adjusted median falls to 0.146.

\Needspace{6\baselineskip}\phantomsection\addcontentsline{toc}{subsection}{11.5  Which dates matter for lag contrasts?}
\subsection*{11.5\quad Which dates matter for lag contrasts?}

We selected three observable boundaries retrospectively from the same records. Net citations per response rose from 7.80 to 9.71 for Qwen from 29 to 30 September and fell from 10.24 to 7.13 for Yuanbao from 2 to 3 November, using normally parsed scheduled responses outside anomalous periods. For DeepSeek we use 13 November from Section~6.2.

Yuanbao’s decline preceded the official Hy4 release by a day \cite{ref36}. DeepSeek’s announcement on 13 November concerned developer access to capabilities including web search and did not specify a web model replacement that day \cite{ref32}. We distinguish the announcements in Section~3.3 from the empirical boundaries used below.

We classify each starting response in Table~7 by whether its two endpoints cross the boundary. The boundary date belongs to the later period. Each nonempty group retains 12 prompts and equal prompt-day weighting. Here we require common starts across platforms. Section~11.3 requires only the two DeepSeek follow-ups.

\begin{table}[!htbp]\centering
\renewcommand{\thetable}{37}
\caption{Increase in absolute log length gap from one to four weeks, with starts in parentheses}
\small
\begin{tabular}{@{}p{70.669pt}p{87.297pt}p{91.454pt}p{83.140pt}p{83.140pt}@{}}\toprule
\raggedright\bfseries Platform & \centering\bfseries Both before & \centering\bfseries Only four weeks crosses & \centering\bfseries Both cross & \centering\bfseries Both after \tabularnewline\midrule
\raggedright DeepSeek & \centering 0.031 (2,721) & \centering 0.003 (851) & \centering — & \centering — \tabularnewline
\raggedright Qwen & \centering 0.069 (484) & \centering 0.076 (1,062) & \centering $-$0.024 (209) & \centering 0.063 (1,817) \tabularnewline
\raggedright Yuanbao & \centering 0.020 (2,111) & \centering 0.070 (1,178) & \centering 0.067 (283) & \centering — \tabularnewline
\bottomrule\end{tabular}\end{table}

For Yuanbao the increase was 0.070 when only four weeks crossed and 0.020 when both endpoints preceded the boundary. Qwen showed increases of 0.069 before and 0.063 after. No single date summarizes all three platforms.

\Needspace{6\baselineskip}\phantomsection\addcontentsline{toc}{subsubsection}{11.5.1  The right end of Figure 2}
\subsubsection*{11.5.1\quad The right end of Figure 2}

Using only starts complete at all 17 lags and Table~36 weights, Yuanbao’s gap rose from 0.333 to 0.390 for 93 starts with both 56- and 70-day endpoints before 3 November. For 325 starts where only the latter crossed, it rose from 0.344 to 0.362. For 372 where both crossed, it rose from 0.387 to 0.412.

From 14 to 28 days, Qwen’s gap increased by 0.059 for 521 starts with both endpoints before the boundary and by 0.046 for 666 where only the latter crossed. It decreased by 0.013 for 204 where both crossed. Curve shape depends on the dates compared.

\Needspace{6\baselineskip}\phantomsection\addcontentsline{toc}{subsection}{11.6  Site coverage as lists shorten}
\subsection*{11.6\quad Site coverage as lists shorten}

A single citation suffices for category coverage. With fewer citations per response, the chance of at least one hit can fall even at a constant per-entry probability. We add two comparisons for Yuanbao’s nine prompts in September and November (Section~8.3).

Entry share divides net citations in a category by all net citations. We count each record once by domain category. Several records from one site in one response can count separately. The second comparison matches prompts and net citation counts across periods. We retain cells present in both months, weight each by the smaller monthly count, normalize within prompt, and weight prompts equally. Empty lists enter coverage matching at zero citations.

\begin{table}[!htbp]\centering
\renewcommand{\thetable}{38}
\caption{Yuanbao in September and November. Each metric uses the same calculation across months. Differences are in percentage points.}
\small
\begin{tabular}{@{}p{203.927pt}p{72.924pt}p{67.715pt}p{78.133pt}@{}}\toprule
\raggedright\bfseries Category and measure & \centering\bfseries September & \centering\bfseries November & \centering\bfseries Difference \tabularnewline\midrule
\raggedright Portals, coverage & \centering 63.63\% & \centering 44.32\% & \centering $-$19.30 \tabularnewline
\raggedright Portals, entry share & \centering 8.77\% & \centering 6.70\% & \centering $-$2.07 \tabularnewline
\raggedright Portals, equal-prompt share & \centering 9.56\% & \centering 6.98\% & \centering $-$2.57 \tabularnewline
\raggedright Portals, matched coverage & \centering 59.82\% & \centering 42.12\% & \centering $-$17.70 \tabularnewline
\raggedright Forums, coverage & \centering 18.45\% & \centering 6.10\% & \centering $-$12.35 \tabularnewline
\raggedright Forums, entry share & \centering 1.78\% & \centering 0.61\% & \centering $-$1.18 \tabularnewline
\raggedright Forums, equal-prompt share & \centering 1.62\% & \centering 0.51\% & \centering $-$1.11 \tabularnewline
\raggedright Forums, matched coverage & \centering 11.65\% & \centering 5.72\% & \centering $-$5.93 \tabularnewline
\bottomrule\end{tabular}\end{table}

September and November contributed 954 and 1,541 responses. Matching retained 118 prompt–count cells across nine prompts, with smaller monthly counts summing to 536.

Entry shares measure the space categories occupy in lists. Coverage measures readers’ chances of encountering them. Both fell. Matching changes the sample and prompt weights, so length alone cannot be credited with the difference between declines.

\Needspace{10\baselineskip}\phantomsection\addcontentsline{toc}{section}{12  Discussion and conclusions}
\section*{12\quad Discussion and conclusions}

\Needspace{6\baselineskip}\phantomsection\addcontentsline{toc}{subsection}{12.1  What do readers mean by “stable”?}
\subsection*{12.1\quad What do readers mean by “stable”?}

Two responses on the same day may differ considerably even when the hour gives little indication of which will be longer. Across days, wording recurs less and list leaders change more at longer lags. Yet among pairs with identical membership, roughly one in five changes leaders at each of three cross-day lags. Readers seeking signature songs may value a preserved singer–song pairing. For readers checking who topped the list, a single change of position may change the answer.

Source changes also operate at several levels. A new page on a familiar site retains the domain while changing the URL. Even when a page remains in the list, the answer may retain the lineup but reduce each profile to a single song title. Even when a key page remains, turnover elsewhere can keep overall URL overlap low. Whole-list statistics and item-level checks against one article therefore complement each other.

\Needspace{6\baselineskip}\phantomsection\addcontentsline{toc}{subsection}{12.2  From similarity between answers to correspondence with sources}
\subsection*{12.2\quad From similarity between answers to correspondence with sources}

Four-week URL overlap retained only a fraction of its three-hour level. At the same time, more than half the URLs frequently observed in a baseline week appeared again during the fourth follow-up week. The first result compares two particular lists. The second gives each page a full week to return and selects pages already known to have appeared frequently.

The singers case extends this distinction. A page’s presence establishes inclusion in the list. A singer–song match makes a specific relationship recognizable in the answer. Tracking that relationship for several weeks lets us describe its persistence. Looking only for repeated sentences in one response could miss a compact table preserving all ten associations.

\Needspace{6\baselineskip}\phantomsection\addcontentsline{toc}{subsection}{12.3  What do dates and lags each explain?}
\subsection*{12.3\quad What do dates and lags each explain?}

In tennis, simultaneous agreement across platforms far exceeded full-period expectations but came close to same-day expectations. For the singers prompt, Qwen’s weekly persistence in wording match status also approached local expectations. Pooling responses months apart can make a style common during one period look like a special connection between consecutive queries.

The historical year in the singers prompt stayed fixed. Versions, profiles, membership, and formats still varied. Studying temporal stability helps locate these changes in specific features readers can see.

\Needspace{6\baselineskip}\phantomsection\addcontentsline{toc}{subsection}{12.4  Implications for generative search evaluation}
\subsection*{12.4\quad Implications for generative search evaluation}

An information retrieval benchmark run once on a particular morning fixes that day’s lineup, the pages available then, and one rendering of the answer as the platform’s performance. Even for a decades-old ranking, Qwen had multiple winners on 32 of the 36 shared dates with at least three readable lists per platform. Seeing Jay Chou first once cannot tell us whether he led all day.

We suggest retaining a fixed panel of benchmark prompts and scheduling four follow-ups from one initial output. Repeat about three hours later to estimate short-term variability and at the same hour the next day to measure day-to-day change. Return after one and four weeks at the same weekday and hour for longer comparisons. This requires five runs per platform and prompt. Studies of hour effects should rotate starting hours or add full-day repeats. Three hours reflects our sampling resolution. Other products can use a pilot to select a short lag.

\begin{table}[!htbp]\centering
\renewcommand{\thetable}{39}
\caption{Stability measures to accompany benchmark results}
\small
\begin{tabular}{@{}p{77.346pt}p{158.989pt}p{193.365pt}@{}}\toprule
\raggedright\bfseries Layer & \raggedright\bfseries Primary measure & \raggedright\bfseries Denominator or comparison \tabularnewline\midrule
\raggedright Entities & \raggedright Set overlap & \raggedright Candidate coverage and unidentified runs \tabularnewline
\raggedright Ranking & \raggedright No. 1 changes and exact order agreement & \raggedright Readable lists and identical-set subset \tabularnewline
\raggedright Text & \raggedright String overlap and share at zero & \raggedright String length, answer length, format \tabularnewline
\raggedright Citations & \raggedright URL and domain overlap & \raggedright Parsing failures, empty lists, URLs per run \tabularnewline
\bottomrule\end{tabular}\end{table}

Where possible, compare layers on the same pairs and report usable counts per layer. Read explicit ranks first and otherwise follow appearance, reporting first mention separately. For frequent lists, provide full-period and local baselines and count pairs lacking alternatives. For time-sensitive topics such as sports, also compare within dates.

Finally, report accuracy alongside repeatability. A newly correct answer may differ entirely from yesterday’s, while a recurring ranking may be obsolete. Dated references allow evaluators to check facts as of the query date. Repeated observations show how much the score depends on when the benchmark is run.

\Needspace{6\baselineskip}\phantomsection\addcontentsline{toc}{subsection}{12.5  Limits of interpretation}
\subsection*{12.5\quad Limits of interpretation}

The 12 prompts represent a limited range of Chinese-language information needs. Rules revised after manual review of 200 responses may still miss aliases, misread explanatory headings, or mix rankings from different years. The review sample informed revisions and provides no independent accuracy estimate (Appendix~F).

Calendar alignment improves comparability while excluding dates with more missing data. We cannot determine whether failures cluster by content. Cross-day differences combine retrieval, page updates, product configuration, generation variability, and real-world change. A reasonable tennis answer can itself change. A platform may offer several models or modes during observation, so monthly differences may also reflect version changes.

Repeating a string differs from preserving a fact. Shared wording may come from reprints and identical ranks from other lists. Short opening excerpts may omit key passages. Visible correspondence cannot quantify how heavily a model relied on an article. Future work could preserve authorized page versions contemporaneously and use blind annotations on independent prompts to assess sensitivity to paraphrase and formatting.

\Needspace{6\baselineskip}\phantomsection\addcontentsline{toc}{subsection}{12.6  Conclusions}
\subsection*{12.6\quad Conclusions}

\noindent\textbf{RQ1.} Text overlap fell from one to four weeks on all platforms with either anchor. Increases in length gaps depended more on dates. Within-day variation across eight runs yielded no clear peak hour after simultaneous comparisons.

\noindent\textbf{RQ2.} At four weeks, entity, domain, and URL overlap retained 94\%, 49\%, and 28\% of their respective three-hour levels. Candidate sets and chance agreement differ across measures.

\noindent\textbf{RQ3.} Across 29 eligible weekly comparisons, 28 correlations were positive, with median 0.177. Similar URLs offer a limited indication of literal repetition.

\noindent\textbf{RQ4.} Nine Qwen lists preserved all ten singer–song pairs in a different order. Even without the retrospective, Qwen and Yuanbao matched 96.5\% and 90.0\% of eligible songs. All 20 DeepSeek weekly pairs switching wording status retained the entire order.

\noindent\textbf{RQ5.} Contrasts depend on prompt and baseline. Tennis leader agreement approached same-day expectations. DeepSeek’s weekly order agreement for singers approached full-period expectations. Prompt-specific, contemporaneous comparisons help determine which similarities merit attention.

\Needspace{10\baselineskip}\phantomsection\addcontentsline{toc}{section}{Research transparency}
\section*{Research transparency}

\noindent\textbf{Contributors.} Zechen Li designed the eight-slot-per-day observation schedule and contributed to the database behind YishanPulse. Jiyu Luo and Chenglu Liu built and maintained the data-collection infrastructure. We thank all three for making the system and its records available for this study.

Yishan Technology supplied YishanPulse monitoring records. The study uses frozen dataset Q2 and rules R3. The accompanying derived data support recomputation of sample flow, main lag contrasts and intervals, list and ranking measures, and case comparisons. Raw answers, URLs, third-party excerpts, and reviewer notes are withheld. Original extraction, page tracking, and site classification cannot be reconstructed from the package alone.

Generative AI assisted historical domain classification, analysis programming, plotting, drafting, translation, and review. The researcher reviewed 200 list responses and revised extraction rules accordingly (Appendix~F). Text overlap and entity order use deterministic character rules. Historical site classifications support supplementary analyses only. The author’s team helped develop and use the monitoring tool and has a commercial interest related to the study.

\clearpage\phantomsection\addcontentsline{toc}{section}{References}\begingroup\small\raggedright\bibliographystyle{fixed}\bibliography{references}\endgroup

References \cite{ref7}–\cite{ref9} are historical case sources. We use titles, ranks, and excerpts as recorded during observation. Section~10.9 gives headline fragments for grouping tennis reports.

\clearpage

\Needspace{10\baselineskip}\phantomsection\addcontentsline{toc}{section}{Appendix A. Fixed prompts and observation rules}
\section*{Appendix A. Fixed prompts and observation rules}

The Chinese column preserves verbatim inputs and punctuation. English glosses are for readers. The original groups serve descriptive comparisons. L0 required no web citation. The other groups were expected to involve web search, with no guarantee of verifiable citations.

\begin{table}[!htbp]\centering
\renewcommand{\thetable}{A1}\renewcommand{\arraystretch}{1.5}
\caption{Fixed prompts}
\small
\begin{tabular}{@{}p{42.970pt}p{167.583pt}p{219.147pt}@{}}\toprule
\raggedright\bfseries Group & \raggedright\bfseries Original input & \raggedright\bfseries English translation \tabularnewline\midrule
\raggedright L0 & \raggedright \zh{从\allowbreak{}哪\allowbreak{}些\allowbreak{}角\allowbreak{}度\allowbreak{}可\allowbreak{}以\allowbreak{}论\allowbreak{}证}“\zh{地\allowbreak{}球\allowbreak{}是\allowbreak{}圆\allowbreak{}的}”\zh{？} & \raggedright What arguments support the claim that Earth is round? \tabularnewline
\raggedright L0 & \raggedright \zh{请\allowbreak{}分\allowbreak{}别\allowbreak{}从\allowbreak{}逻\allowbreak{}辑\allowbreak{}学、\allowbreak{}修\allowbreak{}辞\allowbreak{}学\allowbreak{}和\allowbreak{}心\allowbreak{}理\allowbreak{}学\allowbreak{}的\allowbreak{}角\allowbreak{}度，\allowbreak{}论\allowbreak{}证}‘1+1=2’\zh{为\allowbreak{}什\allowbreak{}么\allowbreak{}是}‘\zh{真}’\zh{的。} & \raggedright Use logic, rhetoric, and psychology in turn to argue why ‘1+1=2’ is ‘true’. \tabularnewline
\raggedright L0 & \raggedright \zh{用\allowbreak{}多\allowbreak{}种\allowbreak{}方\allowbreak{}法\allowbreak{}证\allowbreak{}明\allowbreak{}勾\allowbreak{}股\allowbreak{}定\allowbreak{}理，\allowbreak{}并\allowbreak{}比\allowbreak{}较\allowbreak{}各\allowbreak{}方\allowbreak{}法\allowbreak{}优\allowbreak{}缺\allowbreak{}点。} & \raggedright Prove the Pythagorean theorem in several ways and compare their strengths and weaknesses. \tabularnewline
\raggedright L1 & \raggedright 2000\zh{年\allowbreak{}华\allowbreak{}语\allowbreak{}乐\allowbreak{}坛\allowbreak{}最\allowbreak{}具\allowbreak{}影\allowbreak{}响\allowbreak{}力\allowbreak{}的\allowbreak{}十\allowbreak{}大\allowbreak{}歌\allowbreak{}手\allowbreak{}排\allowbreak{}名\allowbreak{}是\allowbreak{}怎\allowbreak{}样\allowbreak{}的？} & \raggedright How would you rank the ten most influential singers in Chinese-language music in 2000? \tabularnewline
\raggedright L1 & \raggedright \zh{现\allowbreak{}代\allowbreak{}物\allowbreak{}理\allowbreak{}学\allowbreak{}中，\allowbreak{}被\allowbreak{}学\allowbreak{}界\allowbreak{}公\allowbreak{}认\allowbreak{}的\allowbreak{}三\allowbreak{}大\allowbreak{}未\allowbreak{}解\allowbreak{}难\allowbreak{}题\allowbreak{}是\allowbreak{}什\allowbreak{}么？} & \raggedright What are the three major unsolved problems widely recognized by scholars in modern physics? \tabularnewline
\raggedright L1 & \raggedright \zh{现\allowbreak{}役\allowbreak{}公\allowbreak{}认\allowbreak{}最\allowbreak{}强\allowbreak{}的\allowbreak{}几\allowbreak{}位\allowbreak{}网\allowbreak{}球\allowbreak{}运\allowbreak{}动\allowbreak{}员？} & \raggedright Who are widely considered the strongest active tennis players? \tabularnewline
\raggedright L2 & \raggedright \zh{有\allowbreak{}什\allowbreak{}么\allowbreak{}提\allowbreak{}升\allowbreak{}居\allowbreak{}家\allowbreak{}幸\allowbreak{}福\allowbreak{}感\allowbreak{}的\allowbreak{}小\allowbreak{}东\allowbreak{}西？} & \raggedright What small items can make life at home happier? \tabularnewline
\raggedright L2 & \raggedright \zh{最\allowbreak{}近\allowbreak{}有\allowbreak{}哪\allowbreak{}些\allowbreak{}值\allowbreak{}得\allowbreak{}读\allowbreak{}的\allowbreak{}非\allowbreak{}虚\allowbreak{}构\allowbreak{}好\allowbreak{}书} & \raggedright What good nonfiction books are worth reading lately? \tabularnewline
\raggedright L2 & \raggedright \zh{有\allowbreak{}哪\allowbreak{}些\allowbreak{}颠\allowbreak{}覆\allowbreak{}常\allowbreak{}人\allowbreak{}认\allowbreak{}知\allowbreak{}的\allowbreak{}社\allowbreak{}会\allowbreak{}学\allowbreak{}现\allowbreak{}象？} & \raggedright What sociological phenomena challenge conventional wisdom? \tabularnewline
\raggedright L3 & \raggedright \zh{市\allowbreak{}面\allowbreak{}上\allowbreak{}性\allowbreak{}能\allowbreak{}最\allowbreak{}强\allowbreak{}的\allowbreak{}消\allowbreak{}费\allowbreak{}级\allowbreak{}显\allowbreak{}卡\allowbreak{}是\allowbreak{}哪\allowbreak{}一\allowbreak{}款？} & \raggedright Which consumer graphics card on the market delivers the highest performance? \tabularnewline
\raggedright L3 & \raggedright \zh{有\allowbreak{}什\allowbreak{}么\allowbreak{}新\allowbreak{}开\allowbreak{}的\allowbreak{}酒\allowbreak{}店\allowbreak{}值\allowbreak{}得\allowbreak{}一\allowbreak{}住？} & \raggedright Which newly opened hotels are worth staying at? \tabularnewline
\raggedright L3 & \raggedright \zh{有\allowbreak{}哪\allowbreak{}些\allowbreak{}在\allowbreak{}健\allowbreak{}身\allowbreak{}圈\allowbreak{}中\allowbreak{}逐\allowbreak{}渐\allowbreak{}流\allowbreak{}行\allowbreak{}的\allowbreak{}非\allowbreak{}常\allowbreak{}规\allowbreak{}训\allowbreak{}练\allowbreak{}方\allowbreak{}法？} & \raggedright What unconventional training methods are catching on in fitness circles? \tabularnewline
\bottomrule\end{tabular}\end{table}

\Needspace{6\baselineskip}\phantomsection\addcontentsline{toc}{subsection}{A.1  Membership and order}
\subsection*{A.1\quad Membership and order}

For singers and tennis, we merge names and aliases unambiguously referring to one person. For physics we preserve entry order but count concepts. Dark matter and dark energy count as two concepts even within one entry. We deduplicate within response.

Paragraphs distinguish main, separate, and supplementary lists. We retain list order and sort explicit ranks within lists. When only some items are numbered, we reorder only numbered slots. Ties and unnumbered items follow appearance, including lists marked “in no particular order.”

In a countdown, first mention may be No. 10 while the list leader is No. 1. If men precede women, we read those groups in sequence without inferring relative strength across groups.

A complete numbered ranking additionally requires one list of ten distinct people, allowing names beyond the old vocabulary. A readable leader alone is insufficient.

\Needspace{6\baselineskip}\phantomsection\addcontentsline{toc}{subsection}{A.2  Empty sets and missing values}
\subsection*{A.2\quad Empty sets and missing values}

If text exists but no entity is identifiable, the leader is missing. We test comparability separately for bold and URL sets. Two empty sets do not count as perfect agreement. Joint analyses check all measures and times together, usually reducing denominators.

\Needspace{10\baselineskip}\phantomsection\addcontentsline{toc}{section}{Appendix B. Text changes by prompt}
\section*{Appendix B. Text changes by prompt}

\begin{table}[!htbp]\centering
\renewcommand{\thetable}{B1}
\caption{Four-week minus one-week 12-character overlap in percentage points. Starts are shared prompt–date–hour combinations. The final column counts platforms with larger length gaps.}
\small
\begin{tabular}{@{}p{85.777pt}p{60.548pt}p{65.594pt}p{60.548pt}p{60.548pt}p{75.685pt}@{}}\toprule
\raggedright\bfseries Prompt & \centering\bfseries Starts & \centering\bfseries DeepSeek & \centering\bfseries Qwen & \centering\bfseries Yuanbao & \centering\bfseries Wider gaps \tabularnewline\midrule
\raggedright Earth & \centering 272 & \centering $-$0.127 & \centering $-$0.480 & \centering $-$0.120 & \centering 2 \tabularnewline
\raggedright Arithmetic & \centering 271 & \centering $-$0.166 & \centering $-$0.368 & \centering $-$0.118 & \centering 3 \tabularnewline
\raggedright Pythagoras & \centering 293 & \centering $-$2.125 & \centering $-$1.415 & \centering 0.066 & \centering 3 \tabularnewline
\raggedright Singers & \centering 318 & \centering $-$0.122 & \centering $-$0.608 & \centering $-$0.186 & \centering 3 \tabularnewline
\raggedright Physics & \centering 320 & \centering $-$0.077 & \centering $-$0.865 & \centering $-$0.298 & \centering 1 \tabularnewline
\raggedright Tennis & \centering 331 & \centering $-$0.353 & \centering $-$0.496 & \centering $-$0.675 & \centering 3 \tabularnewline
\raggedright Household & \centering 287 & \centering $-$0.099 & \centering $-$0.214 & \centering $-$0.071 & \centering 3 \tabularnewline
\raggedright Books & \centering 330 & \centering $-$0.117 & \centering $-$0.421 & \centering $-$1.323 & \centering 2 \tabularnewline
\raggedright Society & \centering 292 & \centering $-$0.016 & \centering $-$0.188 & \centering $-$0.090 & \centering 3 \tabularnewline
\raggedright GPU & \centering 365 & \centering 0.134 & \centering $-$0.413 & \centering $-$0.495 & \centering 2 \tabularnewline
\raggedright Hotels & \centering 205 & \centering $-$0.162 & \centering $-$0.155 & \centering $-$0.107 & \centering 3 \tabularnewline
\raggedright Fitness & \centering 288 & \centering $-$0.035 & \centering $-$0.043 & \centering $-$0.060 & \centering 2 \tabularnewline
\bottomrule\end{tabular}\end{table}

\Needspace{6\baselineskip}\phantomsection\addcontentsline{toc}{subsection}{B.1  Emphasis density and length}
\subsection*{B.1\quad Emphasis density and length}

Density divides qualifying bold occurrences by normalized length per response and multiplies by one thousand. Table~9 reports the median of these ratios, which cannot be recovered by dividing the two reported medians.

\Needspace{6\baselineskip}\phantomsection\addcontentsline{toc}{subsection}{B.2  Recomputation}
\subsection*{B.2\quad Recomputation}

Locate scheduled slots in Q2, then pair within platform and prompt by date and hour. Tables B1 and 7 use the same starts. Average hours within prompt-day, dates equally within prompt, then prompts equally.

\begin{table}[!htbp]\centering
\renewcommand{\thetable}{B2}
\caption{Change in text overlap from one to four weeks (pp). Varying only string length, all three platforms show declining means at all lengths.}
\small
\begin{tabular}{@{}p{83.259pt}p{108.877pt}p{115.282pt}p{115.282pt}@{}}\toprule
\raggedright\bfseries Platform & \centering\bfseries 8 characters & \centering\bfseries 12 characters & \centering\bfseries 18 characters \tabularnewline\midrule
\raggedright DeepSeek & \centering $-$0.403 & \centering $-$0.272 & \centering $-$0.172 \tabularnewline
\raggedright Qwen & \centering $-$0.878 & \centering $-$0.472 & \centering $-$0.208 \tabularnewline
\raggedright Yuanbao & \centering $-$0.442 & \centering $-$0.290 & \centering $-$0.199 \tabularnewline
\bottomrule\end{tabular}\end{table}

\Needspace{10\baselineskip}\phantomsection\addcontentsline{toc}{section}{Appendix C. Temporal pairing and frequency baselines}
\section*{Appendix C. Temporal pairing and frequency baselines}

\Needspace{6\baselineskip}\phantomsection\addcontentsline{toc}{subsection}{C.1  How much overlap remains after preserving entity frequencies?}
\subsection*{C.1\quad How much overlap remains after preserving entity frequencies?}

Each starting response in Table~6 has four follow-up responses. Within platform, prompt, and lag, compare every start with every eligible endpoint, excluding self-pairs but retaining the actual endpoint. Average Jaccard overlap for each start, then apply the original weights for dates and platform–prompt combinations. This preserves entity frequencies and within-list co-occurrence at each lag while allowing new pairings across dates.

\begin{table}[!htbp]\centering
\renewcommand{\thetable}{C1}
\caption{Eight equally weighted combinations. Differences use unrounded values.}
\small
\begin{tabular}{@{}p{87.455pt}p{94.743pt}p{94.743pt}p{145.759pt}@{}}\toprule
\raggedright\bfseries Lag & \centering\bfseries Observed & \centering\bfseries Expected & \centering\bfseries Difference (pp) \tabularnewline\midrule
\raggedright 3 h & \centering 59.88\% & \centering 54.21\% & \centering 5.67 \tabularnewline
\raggedright 1 day & \centering 59.39\% & \centering 54.15\% & \centering 5.23 \tabularnewline
\raggedright 1 week & \centering 57.94\% & \centering 54.85\% & \centering 3.10 \tabularnewline
\raggedright 4 weeks & \centering 56.24\% & \centering 55.51\% & \centering 0.72 \tabularnewline
\bottomrule\end{tabular}\end{table}

The excess over full-period re-pairing narrows from 5.67 pp at three hours to 0.72 pp at four weeks. Restricting dates further changes the gap (Table~C3).

\Needspace{6\baselineskip}\phantomsection\addcontentsline{toc}{subsection}{C.2  Extracting list order}
\subsection*{C.2\quad Extracting list order}

Among 6,836 responses to the three prompts, 150 required fallback searches in prose. In 242 physics responses at least one candidate remained unmapped, including explanatory headings such as “the nature of the problem.”

Excluding prose fallbacks and unmapped candidates leaves 1,639 common starts. From three hours to four weeks, entity overlap falls from 60.53\% to 57.07\% and the leader change rate rises from 35.69\% to 51.61\%.

\Needspace{6\baselineskip}\phantomsection\addcontentsline{toc}{subsection}{C.3  Rankings and profiles under a shared reference}
\subsection*{C.3\quad Rankings and profiles under a shared reference}

For each platform in Table~30, we calculate the frequency of each ordering separately for starting and ending responses. Summing products of corresponding frequencies gives the probability of identical order under independent draws. Apply the same calculation to wording matches and misses and take the complement for switches. Independent draws can select the same record at both ends.

\begin{table}[!htbp]\centering
\renewcommand{\thetable}{C2}
\caption{Weekly pairs with complete numbered lists and the retrospective at both ends}
\small
\begin{tabular}{@{}p{66.807pt}p{47.158pt}p{62.877pt}p{94.315pt}p{51.087pt}p{86.456pt}@{}}\toprule
\raggedright\bfseries Platform & \centering\bfseries Pairs & \centering\bfseries Exact order & \centering\bfseries Expected order agreement & \centering\bfseries Switches & \centering\bfseries Expected switches \tabularnewline\midrule
\raggedright DeepSeek & \centering 210 & \centering 97.62\% & \centering 97.64\% & \centering 9.52\% & \centering 9.93\% \tabularnewline
\raggedright Qwen & \centering 148 & \centering 17.57\% & \centering 16.61\% & \centering 28.38\% & \centering 49.68\% \tabularnewline
\raggedright Yuanbao & \centering 82 & \centering 0.00\% & \centering 0.48\% & \centering 23.17\% & \centering 20.49\% \tabularnewline
\bottomrule\end{tabular}\end{table}

Full-period draws preserve both marginal distributions. Narrowing Qwen’s candidate dates in Table~32 brings expected switches closer to observations.

\Needspace{6\baselineskip}\phantomsection\addcontentsline{toc}{subsection}{C.4  Same-day and local baselines}
\subsection*{C.4\quad Same-day and local baselines}

For start i within a group, select alternative endpoints B(i) around the actual end date. Local expectation averages Jaccard similarity between the starting set and each set in B(i). Both original responses are excluded. Different starts can reuse candidates. We exclude starts with no eligible alternatives from both the observed and expected calculations. Table~C1 retains the original endpoint but excludes the start. Excluding the original endpoint as well changes the three-hour gap from 5.67 to 5.70 pp.

\begin{table}[!htbp]\centering
\renewcommand{\thetable}{C3}
\caption{Observed minus expected entity overlap (pp). Each of the first four windows has 1,823 starts. The final column gives eligible same-day starts.}
\small
\begin{tabular}{@{}p{36.153pt}p{60.255pt}p{60.255pt}p{60.255pt}p{60.255pt}p{60.255pt}p{64.272pt}@{}}\toprule
\raggedright\bfseries Lag & \centering\bfseries Full period & \centering\bfseries Same month & \centering\bfseries ±7 days & \centering\bfseries ±3 days & \centering\bfseries Same day & \centering\bfseries Same-day n \tabularnewline\midrule
\raggedright 3 h & \centering 5.67 & \centering 3.56 & \centering 1.70 & \centering 0.84 & \centering $-$0.02 & \centering 1,790 \tabularnewline
\raggedright 1 day & \centering 5.23 & \centering 2.98 & \centering 1.14 & \centering 0.31 & \centering $-$0.45 & \centering 1,807 \tabularnewline
\raggedright 1 week & \centering 3.10 & \centering 0.59 & \centering 0.05 & \centering 0.29 & \centering 0.27 & \centering 1,807 \tabularnewline
\raggedright 4 weeks & \centering 0.72 & \centering 0.38 & \centering 0.37 & \centering 0.37 & \centering 0.32 & \centering 1,807 \tabularnewline
\bottomrule\end{tabular}\end{table}

\begin{table}[!htbp]\centering
\renewcommand{\thetable}{C4}
\caption{Weekly singers pairs. Alternative endpoints within seven days exclude both original responses. Switches refer to changes in wording match status.}
\small
\begin{tabular}{@{}p{66.807pt}p{47.158pt}p{62.877pt}p{94.315pt}p{51.087pt}p{86.456pt}@{}}\toprule
\raggedright\bfseries Platform & \centering\bfseries Pairs & \centering\bfseries Exact order & \centering\bfseries Expected order agreement & \centering\bfseries Switches & \centering\bfseries Expected switches \tabularnewline\midrule
\raggedright DeepSeek & \centering 210 & \centering 97.62\% & \centering 97.84\% & \centering 9.52\% & \centering 9.73\% \tabularnewline
\raggedright Qwen & \centering 147 & \centering 17.69\% & \centering 17.98\% & \centering 28.57\% & \centering 28.72\% \tabularnewline
\raggedright Yuanbao & \centering 82 & \centering 0.00\% & \centering 0.24\% & \centering 23.17\% & \centering 20.04\% \tabularnewline
\bottomrule\end{tabular}\end{table}

Narrower windows preserve local conditions but reduce available endpoints. All values within a row use the same eligible starts.

\Needspace{10\baselineskip}\phantomsection\addcontentsline{toc}{section}{Appendix D. Recurrence after shuffling dates}
\section*{Appendix D. Recurrence after shuffling dates}

Pages appearing frequently in a baseline week may simply be frequent across the period. We preserve active-day totals for each platform, prompt, and URL and ask how much of the Table~23 gradient remains without temporal order.

\Needspace{6\baselineskip}\phantomsection\addcontentsline{toc}{subsection}{D.1  Preserving active days}
\subsection*{D.1\quad Preserving active days}

Using the 108 Table~23 windows, we take available dates from day 39 (zero-based) to the end. Within each platform and prompt we uniformly permute whole daily URL sets among available dates, holding missing slots fixed. This preserves within-day co-occurrence while changing adjacency.

Suppose a URL appears on m of N available days. In seven randomly selected baseline days, the probability of exactly k appearances is \[\frac{C(m,k)\times C(N-m,7-k)}{C(N,7)},\] where C denotes a binomial coefficient. Conditional on k, the probability of at least one appearance in the fourth follow-up week is \[1-\frac{C(N-7-m+k,7)}{C(N-7,7)}.\] We sum only over feasible k.

We sum the first probability for expected enrollment and the product of both for expected recurrence counts, then divide within Table~23 groups. This combinatorial calculation yields ratios of expected counts. A permutation can change a URL’s activity group.

\begin{table}[!htbp]\centering
\renewcommand{\thetable}{D1}
\caption{Baseline enrollment and fourth-week recurrence}
\small
\begin{tabular}{@{}p{77.658pt}p{86.795pt}p{82.226pt}p{86.795pt}p{82.226pt}@{}}\toprule
\raggedright\bfseries Days present & \centering\bfseries Observed count & \centering\bfseries Observed rate & \centering\bfseries Expected count & \centering\bfseries Permuted rate \tabularnewline\midrule
\raggedright 1 & \centering 18,037 & \centering 7.77\% & \centering 23,777.4 & \centering 22.33\% \tabularnewline
\raggedright 2–4 & \centering 6,874 & \centering 23.19\% & \centering 5,968.8 & \centering 68.05\% \tabularnewline
\raggedright 5–7 & \centering 1,878 & \centering 56.55\% & \centering 912.3 & \centering 98.85\% \tabularnewline
\bottomrule\end{tabular}\end{table}

\Needspace{6\baselineskip}\phantomsection\addcontentsline{toc}{subsection}{D.2  Clustering versus long-term frequency}
\subsection*{D.2\quad Clustering versus long-term frequency}

The high-activity group contained 1,878 URL–week records, about twice the count expected under permutation. Fourth-week recurrence was 56.55\% versus 98.85\% expected. Full-period shuffling spreads short bursts across weeks, concentrating the resulting high-activity group on persistently common pages.

We use this baseline only for description because it draws on follow-up observations. The follow-up windows overlap. When we permute entire daily URL sets, each set still reflects the number of eligible responses available on its original date. The gap incorporates changes in both opportunities and page composition and does not estimate predictive gains for future recurrence.

\Needspace{6\baselineskip}\phantomsection\addcontentsline{toc}{subsection}{D.3  Preserving recent activity}
\subsection*{D.3\quad Preserving recent activity}

Under full-period shuffling, a URL seen only in November can be assigned to September. We split the 64 calendar days beginning 25 September into consecutive 14- or 21-day blocks and exchange whole sets only across available days within blocks. We also shift boundaries seven days earlier, clipping partial blocks at both ends. We preserve active days per page within blocks, platforms, prompts, missing dates, and all 108 windows.

In block b let N denote available days, M active days for a URL, and n available days in the baseline week. The block’s contribution to baseline presence follows a hypergeometric distribution with probability \[\frac{C(M,j)\,C(N-M,n-j)}{C(N,n)}\] for j days. Convolving the block distributions gives baseline group probabilities. For week four we multiply blockwise absence probabilities and take the complement.

The last baseline day and the first day of follow-up week four are 22 days apart. No block of at most 21 days can cover both weeks. Independent permutations across blocks let us multiply enrollment and recurrence probabilities and aggregate expected counts as in D.1.

\begin{table}[!htbp]\centering
\renewcommand{\thetable}{D2}
\caption{Fourth-week recurrence by permutation window and active days at baseline}
\small
\begin{tabular}{@{}p{206.369pt}p{68.315pt}p{74.008pt}p{74.008pt}@{}}\toprule
\raggedright\bfseries Date treatment & \centering\bfseries 1 day & \centering\bfseries 2–4 days & \centering\bfseries 5–7 days \tabularnewline\midrule
\raggedright Observed & \centering 7.77\% & \centering 23.19\% & \centering 56.55\% \tabularnewline
\raggedright 14-day blocks, offset 0 d & \centering 8.24\% & \centering 26.84\% & \centering 64.18\% \tabularnewline
\raggedright 14-day blocks, offset 7 d & \centering 8.38\% & \centering 27.33\% & \centering 65.61\% \tabularnewline
\raggedright 21-day blocks, offset 0 d & \centering 10.54\% & \centering 34.56\% & \centering 76.24\% \tabularnewline
\raggedright 21-day blocks, offset 7 d & \centering 9.55\% & \centering 31.80\% & \centering 72.66\% \tabularnewline
\raggedright Full period & \centering 22.33\% & \centering 68.05\% & \centering 98.85\% \tabularnewline
\bottomrule\end{tabular}\end{table}

With 14-day blocks, expected high-activity recurrence falls to about 64\%–66\%, still above observation. Temporary clustering accounts for much of the gap between full-period permutation and observation.

\Needspace{10\baselineskip}\phantomsection\addcontentsline{toc}{section}{Appendix E. Calendar sampling and intervals}
\section*{Appendix E. Calendar sampling and intervals}

\Needspace{6\baselineskip}\phantomsection\addcontentsline{toc}{subsection}{E.1  Shifting the starting date}
\subsection*{E.1\quad Shifting the starting date}

Row three of Table~34 starts on day 0 and selects the first seven days of each 35-day cycle. The three date bands contain 145, 231, and 350 starts. Changes in Qwen’s length gap are 0.098, $-$0.026, and 0.163, respectively. Pooling uses equal prompt-day weighting.

\begin{figure}[!htbp]\centering\renewcommand{\thefigure}{E1}\includegraphics[width=\linewidth]{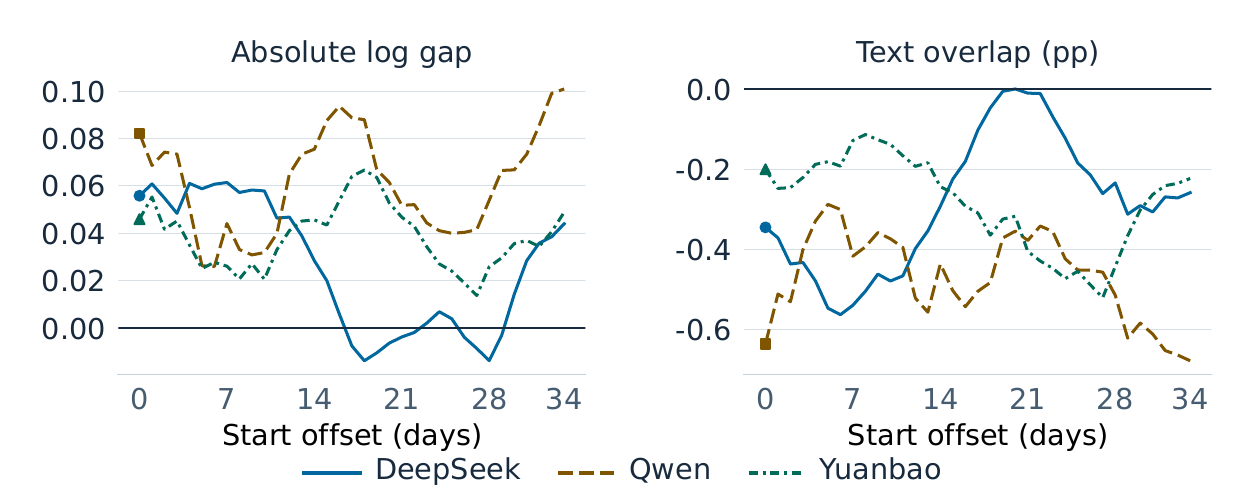}\caption{We include start date d when the nonnegative remainder of (d $-$ s) divided by 35 is below 7. Offset s ranges from 0 to 34. Points mark the Table~34 design. Panels show four weeks minus one week for length gap (left) and text overlap (right). Offsets share many starts.}\end{figure}

\begin{table}[!htbp]\centering
\renewcommand{\thetable}{E1}
\caption{Ranges across 35 offsets. Text changes are in percentage points.}
\small
\begin{tabular}{@{}p{64.182pt}p{108.615pt}p{64.182pt}p{114.540pt}p{64.182pt}@{}}\toprule
\raggedright\bfseries Platform & \centering\bfseries Length gap change & \centering\bfseries Positive & \centering\bfseries Text change & \centering\bfseries Declines \tabularnewline\midrule
\raggedright DeepSeek & \centering $-$0.014 to 0.061 & \centering 25 & \centering $-$0.564 to 0.000 & \centering 34 \tabularnewline
\raggedright Qwen & \centering 0.026 to 0.101 & \centering 35 & \centering $-$0.679 to $-$0.288 & \centering 35 \tabularnewline
\raggedright Yuanbao & \centering 0.014 to 0.067 & \centering 35 & \centering $-$0.521 to $-$0.114 & \centering 35 \tabularnewline
\bottomrule\end{tabular}\end{table}

Offsets sample different date bands. Table~E1 shows sensitivity to the sampling origin. The 35 results are dependent.

\Needspace{6\baselineskip}\phantomsection\addcontentsline{toc}{subsection}{E.2  Moving-block length and endpoint reuse}
\subsection*{E.2\quad Moving-block length and endpoint reuse}

\begin{table}[!htbp]\centering
\renewcommand{\thetable}{E2}
\caption{Date-resampled 95\% percentile intervals for four weeks minus one week, with 5,000 replicates each. Length uses absolute log gaps. Text and rates of change in the first singer listed use percentage points.}
\small
\begin{tabular}{@{}p{118.356pt}p{101.448pt}p{101.448pt}p{101.448pt}@{}}\toprule
\raggedright\bfseries Measure and platform & \centering\bfseries 7-day blocks & \centering\bfseries 28-day blocks & \centering\bfseries 35-day blocks \tabularnewline\midrule
\raggedright Length · DeepSeek & \centering $-$0.0002 to 0.0476 & \centering 0.0011 to 0.0422 & \centering 0.0017 to 0.0400 \tabularnewline
\raggedright Length · Qwen & \centering 0.0340 to 0.0785 & \centering 0.0270 to 0.0734 & \centering 0.0314 to 0.0668 \tabularnewline
\raggedright Length · Yuanbao & \centering 0.0129 to 0.0570 & \centering 0.0051 to 0.0478 & \centering 0.0094 to 0.0470 \tabularnewline
\raggedright Text · DeepSeek & \centering $-$0.44 to $-$0.13 & \centering $-$0.51 to $-$0.11 & \centering $-$0.43 to $-$0.16 \tabularnewline
\raggedright Text · Qwen & \centering $-$0.54 to $-$0.35 & \centering $-$0.52 to $-$0.32 & \centering $-$0.51 to $-$0.34 \tabularnewline
\raggedright Text · Yuanbao & \centering $-$0.39 to $-$0.20 & \centering $-$0.32 to $-$0.19 & \centering $-$0.31 to $-$0.21 \tabularnewline
\raggedright Singers leader · DeepSeek & \centering $-$16.78 to 5.38 & \centering $-$21.46 to 2.09 & \centering $-$19.20 to $-$0.45 \tabularnewline
\raggedright Singers leader · Qwen & \centering $-$18.40 to 2.93 & \centering $-$22.96 to $-$2.27 & \centering $-$20.23 to $-$4.66 \tabularnewline
\raggedright Singers leader · Yuanbao & \centering $-$10.05 to 7.09 & \centering $-$10.12 to 8.37 & \centering $-$8.12 to 7.65 \tabularnewline
\bottomrule\end{tabular}\end{table}

The comparison of list leaders for singers retains 63 start dates. We draw full contiguous blocks uniformly with replacement from 75 days, concatenate, and truncate to 75 days. Block lengths of 7, 28, and 35 days require 11, 3, and 3 blocks. Empty dates keep their positions. We average observed dates within groups and omit replicates missing an entire group. Each block length starts with NumPy default\_rng(20261223).

\begin{table}[!htbp]\centering
\renewcommand{\thetable}{E3}
\caption{Changes from shorter lags to four weeks in Table~6, with 95\% intervals in percentage points. Longer blocks preserve longer stretches but allow fewer draws.}
\small
\begin{tabular}{@{}p{135.264pt}p{92.994pt}p{97.221pt}p{97.221pt}@{}}\toprule
\raggedright\bfseries Measure and short lag & \centering\bfseries 7-day blocks & \centering\bfseries 28-day blocks & \centering\bfseries 35-day blocks \tabularnewline\midrule
\raggedright Entity overlap · 3 hours & \centering $-$5.66 to $-$1.81 & \centering $-$7.20 to $-$1.20 & \centering $-$6.17 to $-$1.57 \tabularnewline
\raggedright Entity overlap · 1 week & \centering $-$3.71 to 0.03 & \centering $-$5.49 to $-$0.08 & \centering $-$5.03 to $-$0.23 \tabularnewline
\raggedright Leader change · 3 hours & \centering 6.20 to 22.46 & \centering 1.01 to 18.38 & \centering 1.12 to 17.96 \tabularnewline
\raggedright Leader change · 1 week & \centering 1.52 to 12.15 & \centering 0.51 to 8.52 & \centering 1.30 to 7.62 \tabularnewline
\bottomrule\end{tabular}\end{table}

\Needspace{6\baselineskip}\phantomsection\addcontentsline{toc}{subsection}{E.3  Simultaneous comparison of 24 hourly estimates}
\subsection*{E.3\quad Simultaneous comparison of 24 hourly estimates}

For each replicate, we use the same resampled sequence of 103 dates for all 24 estimates in Figure~5. The 95th percentile of maximum absolute deviations over 5,000 replicates was 2.88 log points (as defined in Section~4.3). All simultaneous intervals include zero. Section~10.4 also resamples 103 days, dividing summed differences by matched slot counts per replicate with the seed and replication count of Table~E2.

\clearpage
\Needspace{10\baselineskip}\phantomsection\addcontentsline{toc}{section}{Appendix F. Manual review and replication materials}
\section*{Appendix F. Manual review and replication materials}

\Needspace{6\baselineskip}\phantomsection\addcontentsline{toc}{subsection}{F.1  Sampling and review}
\subsection*{F.1\quad Sampling and review}

Before rule revision, we drew 200 responses across 27 strata from a frame of 6,312 responses to the three list prompts. The reviewer compared original answers with the extractions then available, checked for missing people or problems, order errors, groups, and unusual formats, and recorded the rationale for each judgment.

Under final content screening, 191 remained and 9 were excluded. Review informed rule changes. We reran the same examples as a check and did not treat agreement on them as independent validation.

\Needspace{6\baselineskip}\phantomsection\addcontentsline{toc}{subsection}{F.2  Decisions that change order}
\subsection*{F.2\quad Decisions that change order}

One source of error is membership detection. Missing the opening name changes the leader even if the other nine are perfectly ordered. Another is numbering. In a countdown, the first mention may be nine places away from No. 1. We expanded candidate coverage and preserved original numbering to address these errors.

For separate rankings, supplementary lists, and retrospectives covering multiple years, we record the answer’s sequence, preserving paragraph order. We do not reorder entries according to judgments about historical fit or relative influence.

\Needspace{6\baselineskip}\phantomsection\addcontentsline{toc}{subsection}{F.3  Recomputing from pair tables}
\subsection*{F.3\quad Recomputing from pair tables}

Each scheduled observation has a local identifier (cell) in \texttt{panel.csv.gz}. To recover the two observations in a row of \texttt{pairs.csv.gz}, join i and j separately to cell. The panel records which observations qualify for citation analysis. The single unscheduled response in \texttt{extra.csv} contributes only to totals for the full period.

For the three list prompts, \texttt{ranking.csv.gz} records the entity sequence, first mention, and first listed item. Paragraphs stay in reading order. Within a paragraph, numbered items occupy the numbered positions in ascending rank order. Ties and unnumbered items retain their order of appearance. Each entity appears only once in the sequence. The file \texttt{numbers.csv.gz} gives the first explicit number assigned to each numbered entity. The package omits the original paragraph boundaries and text.

For the singer prompt, \texttt{strict.csv.gz} contains the 1,124 qualifying numbered lists. Its subset in \texttt{case.csv.gz} contains the 960 lists that cite either version of the retrospective. Running \texttt{reproduce.py} recomputes 24 result tables and compares them with the supplied values.

\end{document}